\documentclass[final,3p,twocolumn,nopreprintline]{elsarticle}

\usepackage{amsmath,amssymb}
\usepackage{booktabs}
\usepackage{enumitem}
\usepackage{graphicx}
\usepackage{float}
\usepackage{placeins}
\usepackage{multirow}
\usepackage{tabularx}
\usepackage{xcolor}

\AddToHook{env/figure/begin}{%
  \setlength{\abovecaptionskip}{3pt}%
  \setlength{\belowcaptionskip}{0pt}%
}
\AddToHook{env/figure*/begin}{%
  \setlength{\abovecaptionskip}{3pt}%
  \setlength{\belowcaptionskip}{0pt}%
}
\makeatletter
\renewcommand\section{\@startsection{section}{1}{\z@}%
  {10\p@ \@plus 2\p@ \@minus \p@}%
  {4\p@ \@plus \p@ \@minus \p@}%
  {\normalsize\bfseries\boldmath}}
\renewcommand\subsection{\@startsection{subsection}{2}{\z@}%
  {7\p@ \@plus \p@ \@minus \p@}%
  {2\p@ \@plus .5\p@ \@minus .5\p@}%
  {\normalfont\normalsize\itshape}}
\renewcommand\subsubsection{\@startsection{subsubsection}{3}{\z@}%
  {5\p@ \@plus \p@ \@minus \p@}%
  {\p@}%
  {\normalfont\normalsize\itshape}}
\makeatother

\newcommand{\method}{Agent-Polycube}
\newcommand{\figurecaption}{%
  \par\nointerlineskip
  \caption
}

\usepackage[colorlinks=true,breaklinks=true,pdftex]{hyperref}

\journal{}

\biboptions{numbers,square}

\begin{document}

\begin{frontmatter}

\title{Agent-Polycube: An AI-Agent-Guided CAD-to-IGA Framework for Polycube, All-Hexahedral Control Mesh, and Volumetric Spline Construction}

\author[1]{Yuxuan Yu\corref{cor1}}
\ead{yuyuxuan@dhu.edu.cn}

\author[1]{Honghua Lou}

\author[2]{Hua Tong}

\author[2]{Yongjie Jessica Zhang\corref{cor1}}
\ead{jessicaz@andrew.cmu.edu}

\address[1]{Institute of Artificial Intelligence, School of Information and
Intelligent Science, Donghua University, 2999 North Renmin Road,
Shanghai 201620, China}

\address[2]{Department of Mechanical Engineering, Carnegie Mellon University,
5000 Forbes Ave, Pittsburgh, PA 15213, USA}

\cortext[cor1]{Corresponding authors}

\begin{abstract}
  Constructing volumetric spline representations from boundary representation (B-Rep) geometries remains challenging in isogeometric analysis (IGA). Polycube structures serve as parametric domains for all-hexahedral (all-hex) control mesh generation. However, automatically constructing polycube structures for complex geometries remains difficult. The previous learning-based methods make polycube construction from input geometries more automatic, but applying them to more complex models can lead to higher computational costs. In this paper, we present Agent-Polycube, a novel AI-agent-guided CAD-to-IGA framework that uses a multimodal large language model (MLLM) to design polycube structures from observations of an input triangular mesh. The same agent system supports mechanical-part and organic-shape routes, each with a fixed sequence of stages. Mechanical-part design uses partition references, hole records, measurements for each partition region, and example cards. For organic shapes, the MLLM selects an orientation and identifies body parts, such as limbs, and records the number of each part type and where each part connects to the main body. These observations guide the MLLM's selection of grid dimensions and arrangements of Cube and oriented through-hole Cube (THC) primitives, leaving the remaining grid cells Empty. Geometric tools construct candidate polycube structures and report topology and local boundary defects. The MLLM uses this feedback and visual comparison to revise the arrangement before selecting a candidate polycube structure for final geometric verification. The agent generated 101 candidate polycube structures for 44 input geometries. All 101 structures passed the final topology and local boundary checking. The generated polycube structures are used for parametric mapping and subdivision to produce all-hex control meshes. After improving mesh quality, we construct truncated hierarchical volumetric splines on the resulting control meshes. We then extract B\'{e}zier elements for IGA.
\end{abstract}

% \begin{highlights}
% \item An AI agent designs primitive grids for polycube construction in CAD-to-IGA.
% \item Geometric observations guide feature layouts beyond genus matching.
% \item Program feedback and visual comparison guide polycube revision.
% \end{highlights}


\end{frontmatter}

\raggedbottom

\section{Introduction}

Isogeometric analysis (IGA) integrates computer-aided design (CAD) and finite
element analysis by using spline basis functions for both geometry
representation and numerical analysis~\cite{Hughes05a}. Most CAD models use
boundary representation (B-Rep), whereas solid-domain IGA requires volumetric
spline representations. Constructing volumetric splines from complex B-Rep
geometries therefore remains a major challenge. An all-hexahedral (all-hex)
control mesh can provide a basis for this construction. To generate such meshes,
polycube-based methods use polycube structures as parametric domains and
establish a correspondence between the polycube boundary and the input
surface. The parametric domain is then discretized into hex elements, which are
mapped to the physical domain to form the all-hex control
mesh~\cite{Wang07polycubesplines,LiBo2012,HZ2015CMAME}. The choice of polycube
structure influences both mapping and the resulting control mesh.

The earlier HexGen and Hex2Spline pipeline connects polycube construction with
all-hex control mesh generation and volumetric spline construction for
IGA~\cite{yu2020hexgen,wei17a}. For geometries with complex features, the
initial surface segmentation may not correspond to a valid polycube
structure~\cite{pietroni_hex-mesh_2023}. Case-dependent adjustments to the
segmentation and labeling are then needed to satisfy geometric and topological
constraints. This limitation motivates a more automated polycube construction
method for all-hex control mesh generation and volumetric spline construction.

Subsequent learning-based polycube construction methods use structure-class
prediction and diffusion~\cite{yu_dl-polycube_2025,yu_ddpm-polycube_2026,yu_eddpm-polycube_2026}.
These methods automate parts of polycube construction. However, for
context-conditioned diffusion, the number of candidate structural contexts
grows with the primitive-placement grid, which can increase the computational
cost of context search. Genus constraints remove some combinations but do not
fully determine the arrangement of holes, separating walls, and blind ends.
This motivates a method that uses observations of the input geometry to guide
primitive-grid design directly.

In this paper, we present \method, a novel AI-agent-guided CAD-to-IGA framework
for constructing polycube structures from triangular meshes. A multimodal
large language model (MLLM) uses geometric observations to propose
primitive arrangements, while geometric tools construct and check the
resulting structures. Program feedback and visual comparison guide revisions.
The generated polycube structures serve as
parametric domains for all-hex control mesh and volumetric spline construction.
The main contributions are summarized as follows:
\begin{enumerate}[leftmargin=*]
\item We develop a novel agent-guided method in which an MLLM uses geometric
  observations to select grid dimensions and primitive arrangements, and
  geometric tools construct the corresponding polycube structures. These
  structures serve as parametric domains for all-hex control mesh and volumetric
  spline construction.
\item We propose a feature-guided primitive-grid design strategy that uses
  geometric relationships not determined by genus alone. It combines
  partition references, example cards, orientation selection, and body-part
  identification to guide the placement of Cube and oriented THC primitives.
\item We combine localized program feedback with MLLM-based visual comparison
  to guide revisions of candidate polycube structures. The MLLM uses reported
  topology and local boundary defects, together with geometric views and paired
  cross-sections, to revise primitive arrangements and grid dimensions before
  final geometric verification.
\end{enumerate}

The remainder of this paper is organized as
follows. Section~\ref{sec:related_work} reviews related
work. Section~\ref{sec:pipeline_overview} provides an overview of the
Agent-Polycube pipeline. Section~\ref{sec:geometric_preparation} describes
geometric preparation and observation. Section~\ref{sec:primitive_grid_design}
details primitive-grid design. Section~\ref{sec:candidate_feedback} explains the
construction and feedback-guided correction of candidate polycube structures.
Section~\ref{sec:results} presents the generated polycube structures, all-hex
control meshes, and IGA applications, and discusses limitations. Finally,
Section~\ref{sec:conclusion} concludes the paper and outlines future work.
\section{Related work}
\label{sec:related_work}

Agent-Polycube builds on research in learning- and diffusion-based polycube
construction, AI agents that use geometric tools, all-hex control mesh
generation for IGA, and volumetric spline construction.

\subsection{Learning-based polycube construction and tool-using agents}

Learning-based methods for polycube construction include structure-class
prediction and context-conditioned diffusion. DL-Polycube predicts a predefined
polycube structure class to guide surface
segmentation~\cite{yu_dl-polycube_2025,owen2026survey}.  DDPM-Polycube learns a deformation
from an input geometry to a polycube using a context-conditioned denoising
diffusion probabilistic model (DDPM). Its structural context specifies primitive
types and their arrangement on a grid with two cell positions for primitive
placement, while genus-based filtering limits the candidate arrangements
considered~\cite{yu_ddpm-polycube_2026}.  eDDPM-Polycube extends the primitive
library and uses a $3\times2\times2$ grid, with automated context generation and
hierarchical verification~\cite{yu_eddpm-polycube_2026}. It infers local
contexts for temporary subregions under genus constraints, assembles them into
a global context, and verifies candidate contexts at both levels.
Another diffusion-based method, PolycubeNet by He \textit{et
  al}.~\cite{he2026polycubenetduallatentdiffusionmodel}, uses a conditional
model with dual latent spaces to generate a polycube directly from an input
point cloud.
Related learning-based methods decompose CAD models into hexahedral blocks for
all-hex meshing using topology-aware reinforcement learning or expert
iteration on combinatorial maps~\cite{peng2026topologyawarereinforcementlearningcad,narayanan2026hexitlearninghexahedralblock}.

Language-model agents can also support polycube construction by coordinating
geometric tools. They select tool operations and use the returned observations
to guide subsequent decisions. An MLLM can
additionally interpret images to support these decisions. ReAct
interleaves reasoning, actions, and observations~\cite{yao_react_2023}.
Toolformer studies learning when and how to call
tools~\cite{schick_toolformer_2023}, and feedback-driven methods such as
Reflexion examine how observations can inform later decisions without updating
the model weights~\cite{shinn_reflexion_2023}. In geometric modeling, 3D-GPT
uses language agents to organize procedural 3D
modeling~\cite{sun_3d-gpt_2025}.

\subsection{All-hex control mesh generation for IGA}

In solid-domain IGA, volumetric splines represent geometry and solution
fields~\cite{Hughes05a}. A B-Rep model defines a solid through its boundary,
so constructing a volumetric spline representation requires discretizing the
solid domain.
Compared with tetrahedral (tet)
meshes, hex meshes can achieve comparable accuracy with fewer elements in some
analyses~\cite{benzley1995comparison}. Their regular regions also support the
tensor-product bases used for volumetric splines~\cite{wei17a}. Generating
all-hex meshes that capture boundary features while maintaining element quality
remains difficult for complex geometries~\cite{pietroni_hex-mesh_2023,ref:zhangbook,zhang2013challenges}.

All-hex meshing methods include indirect~\cite{E96}, sweeping~\cite{Zhang20072943,yu2019anatomically}, grid-based~\cite{qian2012automatic,schneiders1996grid,qian2010quality,ZhangJ2006},
polycube-based~\cite{Tarini2004,Wang07polycubesplines,wang2013trivariate,HZ2015CMAME,yu2020hexgen,yu_dl-polycube_2025,yu_ddpm-polycube_2026},
and vector-field-based approaches~\cite{nieser2011cubecover,Li2012AMU,bruckler2024integer,bruckler2022volume}.
Among these approaches, polycube-based methods are well suited to constructing
hex control meshes for IGA: the block arrangement of a polycube structure can
help control the locations of extraordinary edges and extraordinary points~\cite{yu_ddpm-polycube_2026}.
The polycube concept was initially introduced for texture mapping~\cite{Tarini2004}
and was subsequently adopted for volumetric parameterization and all-hex
mesh generation~\cite{Wang07polycubesplines}. Lin \textit{et al}.~\cite{LinJ2008}
developed an automated polycube construction
method, although its applicability to geometries with complex topology is
limited. Huang \textit{et al}.~\cite{huang2014} formulated an $\ell_1$-based
deformation energy over a tet mesh to construct polycube mappings. Fu
\textit{et al}.~\cite{fu2016efficient} incorporated an advanced most-isometric
parameterization (AMIPS) energy to control mapping distortion and reduce
degenerate or inverted elements. Li \textit{et al}.~\cite{li2021interactive}
introduced an interactive pipeline in which user input guides the construction
of higher-quality polycube structures.

Generalized polycubes can represent geometries with more complex
topology~\cite{LiBo2012}.
Related studies have employed centroidal Voronoi tessellation for surface
segmentation and polycube construction~\cite{HZ2015CMAME,HZL2016,yu2020hexgen},
introduced extraordinary edges to improve mesh quality~\cite{guo_cut-enhanced_2020},
and developed structures without interior
extraordinary points~\cite{fang2016all,mandad2022intrinsic}. However, for
B-Rep models with complex surface features, the initial segmentation and
labeling may not produce a valid polycube structure~\cite{pietroni_hex-mesh_2023}.
Case-dependent user interactions are then often needed to satisfy geometric
and topological constraints~\cite{yu2020hexgen,yu_dl-polycube_2025}.

\subsection{Volumetric spline construction}

Volumetric spline construction defines basis functions over a control mesh for
geometry representation and analysis. Existing approaches include non-uniform
rational B-splines (NURBS)~\cite{Zhang20072943,Kuraishi2025},
T-splines~\cite{wang2013trivariate,Terahara2026}, and truncated hierarchical
splines~\cite{wei17a}. T-splines support local refinement, allowing additional
resolution near selected geometric features without refining the entire
domain. Truncated hierarchical splines use truncation to reduce the overlap of
basis functions from different refinement levels. Wei \textit{et
  al}.~\cite{wei17a} developed TH-spline3D, which supports volumetric spline
construction and local refinement on unstructured hex control meshes.

Geometric fitting and refinement also influence how accurately the spline model
represents the input surface. Li \textit{et al}.~\cite{LiBo2012} combined
generalized polycubes with local T-spline refinement to reduce geometric fitting
errors in surface-to-volume conversion. HexGen and
Hex2Spline~\cite{yu2020hexgen} connect polycube-based all-hex control mesh
generation with truncated hierarchical volumetric spline construction.  They
further provide B\'{e}zier extraction for transferring the spline representation
to IGA. Agent-Polycube will adopt these methods to generate
all-hex control meshes from its polycube structures, construct volumetric
splines, and perform IGA.

\section{Overview of the Agent-Polycube pipeline}
\label{sec:pipeline_overview}

\begin{figure*}[t]
\centering
\includegraphics[width=\linewidth]{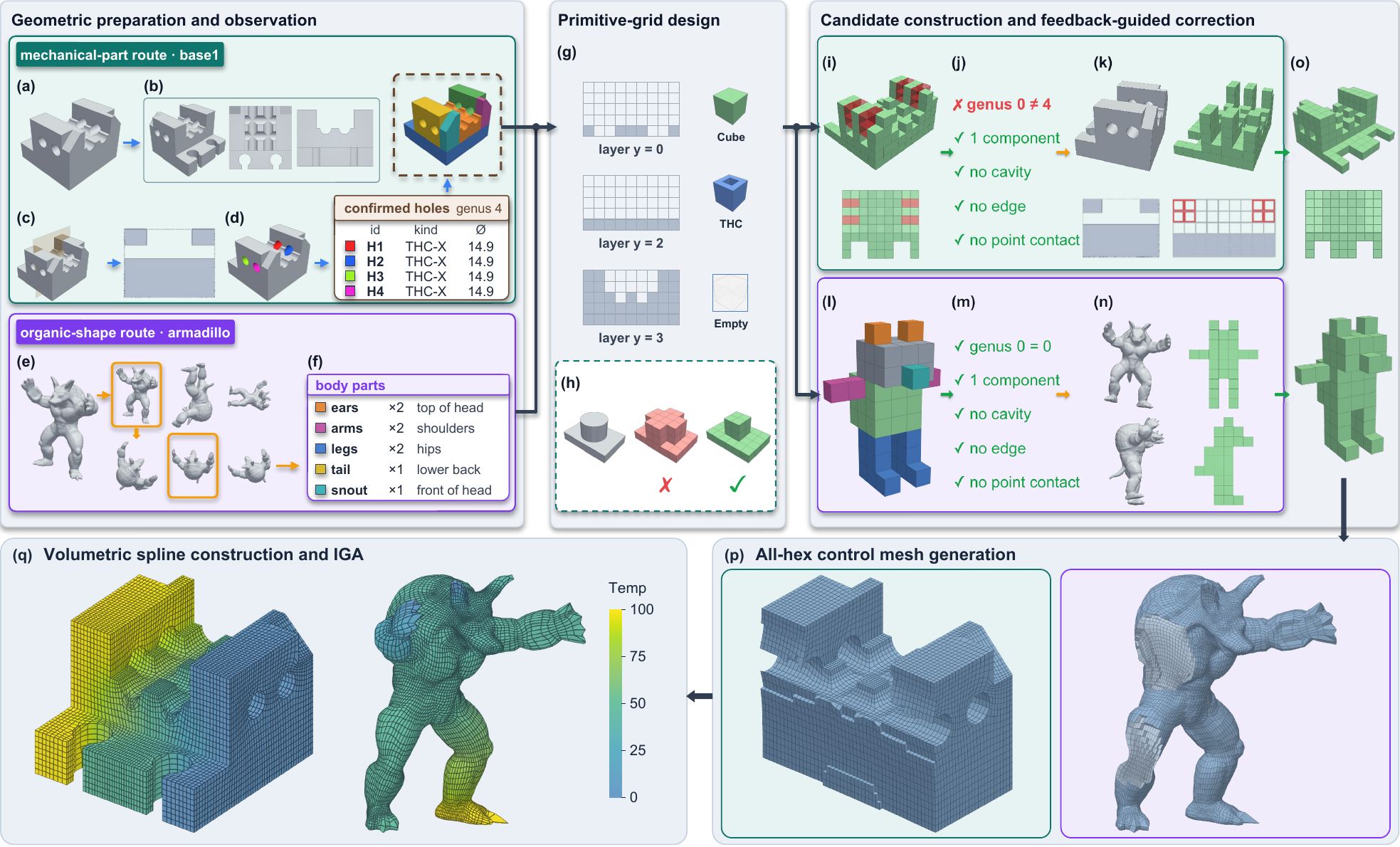}
\figurecaption{Overview of the Agent-Polycube pipeline.  (a) Input geometry for the
  mechanical-part route.  (b) Multiview observations.  (c) Cross-sectional
  observation.  (d) Program-generated hole records.  For the base1 example
  in the mechanical-part route, the dashed box and the table beneath it provide
  geometric references that guide primitive-grid design.  (e)--(f) Orientation
  selection and part identification for organic shapes.  (g) Primitive-grid
  design using Cube, THC, and Empty.  (h) Example cards guiding feature
  representation in the mechanical-part route.  (i)--(k) and (l)--(n)
  Construction of candidate polycube structures, program checking, and visual
  comparison for a mechanical part and an organic shape, respectively. In (n),
  two of the six axis-aligned views used for comparison are shown. Feedback
  guides revision when needed.  (o) Final topology and local boundary checking
  on the selected candidate polycube structure.  (p) Subdivision, parametric mapping, and
  mesh-quality improvement produce all-hex control meshes, shown with some
  elements removed from the views to reveal the mesh interiors.  (q) Volumetric
  spline models with IGA simulation results. On the color bar, Temp is short
  for temperature.}
\label{fig:contribution_overview}
\end{figure*}

Figure~\ref{fig:contribution_overview} illustrates the Agent-Polycube pipeline
from input geometry to IGA. It begins with geometric preparation and observation
for the mechanical-part and organic-shape routes
(Figure~\ref{fig:contribution_overview}(a)--(f)). The MLLM uses these
observations to design a primitive grid
(Figure~\ref{fig:contribution_overview}(g)--(h)). Geometric tools then construct
and inspect candidate polycube structures through program checking and visual
comparison, with feedback guiding correction when needed
(Figure~\ref{fig:contribution_overview}(i)--(n)). The selected candidate
polycube undergoes final topology and local boundary checking
(Figure~\ref{fig:contribution_overview}(o)). Finally, the selected polycube
structure serves as the parametric domain for all-hex control mesh and
volumetric spline construction for IGA
(Figure~\ref{fig:contribution_overview}(p)--(q)).

\section{Geometric preparation and observation}
\label{sec:geometric_preparation}

This section describes the geometric references used to guide polycube
construction. Figure~\ref{fig:contribution_overview}(a)--(f) summarizes the
input geometry, observations, hole records, and organic-shape preparation.
The user selects a route before construction. Each route follows a fixed
sequence, while the MLLM can request additional views or geometric operations
when the available evidence is insufficient.

\begin{figure*}[t]
\centering
\includegraphics[width=\linewidth]{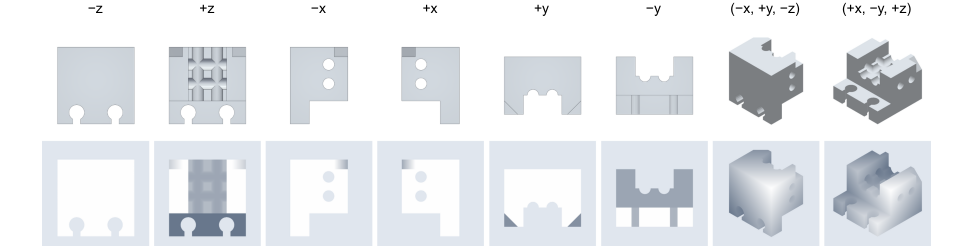}
\figurecaption{Observation of an input geometry from eight directions: six axis-aligned
views and two oblique views.}
\label{fig:input_eight_views}
\end{figure*}

The construction takes a triangular mesh as input.
This mesh can be supplied directly, for example in OBJ
format, or obtained by triangulating the input geometry beforehand.
Its orientation affects how features appear in the views and how they
relate to the grid axes.
The mechanical-part route expects the planar directions of the
input geometry to be aligned with the grid axes. The organic-shape route
first adjusts the orientation of the input geometry to make its parts easier
to identify and align its main directions with the grid axes.

\subsection{Geometric observation and feature analysis}
\label{sec:feature_recognition}

\begin{figure}[!htbp]
\centering
\includegraphics[width=0.8\linewidth]{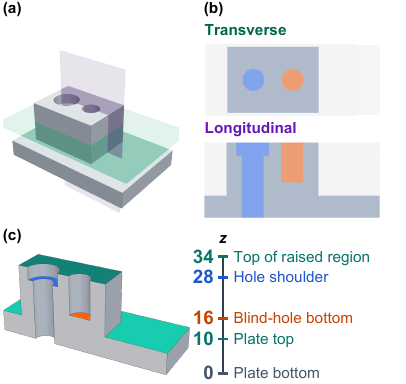}
\figurecaption{Schematic illustration of cross-section and height analysis.
(a) Transverse and longitudinal cross-sections of a mechanical part with
a through hole (blue) and a blind hole (orange).
(b) Planar heights along the $z$-axis.}
\label{fig:cross_section_interpretation}
\label{fig:height_measurements}
\end{figure}

Both routes use multiview images and cross-sections to identify the features
and connections that the candidate polycube structure should represent.
The mechanical-part route also uses height measurements, hole records, and
measurements for each partition region
(Section~\ref{sec:recursive_partitioning}). The organic-shape route uses oriented views
and the part list (Section~\ref{sec:organic_preparation}).

The input geometry is shown in six axis-aligned and two oblique views
(Figure~\ref{fig:input_eight_views}). Each view pairs a shaded image with a
depth image, where nearer surfaces appear brighter. The axis-aligned views
locate features relative to the grid axes, and the oblique views clarify their
3D arrangement. Cross-sections reveal internal features hidden in these exterior
views (Figure~\ref{fig:cross_section_interpretation}(a)).  The tool classifies
points on a cutting plane as solid or empty by counting ray intersections with
the input boundary. A transverse cross-section alone cannot distinguish a
through hole from a blind hole because both may appear as closed contours. A
longitudinal cross-section reveals whether the hole opens at both ends or has a
closed bottom. It also distinguishes an enclosed cavity from an open
channel. The MLLM combines sections from different positions and orientations to
interpret these features.

In addition to the multiview images and cross-sections, the genus provides
a global topological reference for the input geometry. When the input mesh
forms a connected, closed, orientable surface, its genus is
\begin{equation}
 g=1-\frac{\chi}{2},\qquad \chi=V-E+F,
 \label{eq:genus}
\end{equation}
where $\chi$ is the Euler characteristic and $V$, $E$, and $F$ count
the vertices, edges, and triangular faces of the input mesh. The genus
describes global topology: a solid without through holes has genus zero,
while each independent through hole increases it. Blind holes do not change
genus, which does not specify how individual holes connect, so it is combined
with local observations.

For mechanical parts, the height-measurement tool identifies planar regions
perpendicular to a selected grid axis and reports their heights and spatial
extents (Figure~\ref{fig:height_measurements}(b)). The MLLM matches these
levels to features using the views and cross-sections. In the example, the
measurements locate the plate and raised-region surfaces, hole shoulder, and
blind-hole bottom, providing step heights and blind-hole depth. If no suitable
planar surface is available, geometric sampling estimates the height.

\begin{figure}[t]
\centering
\includegraphics[width=0.8\linewidth]{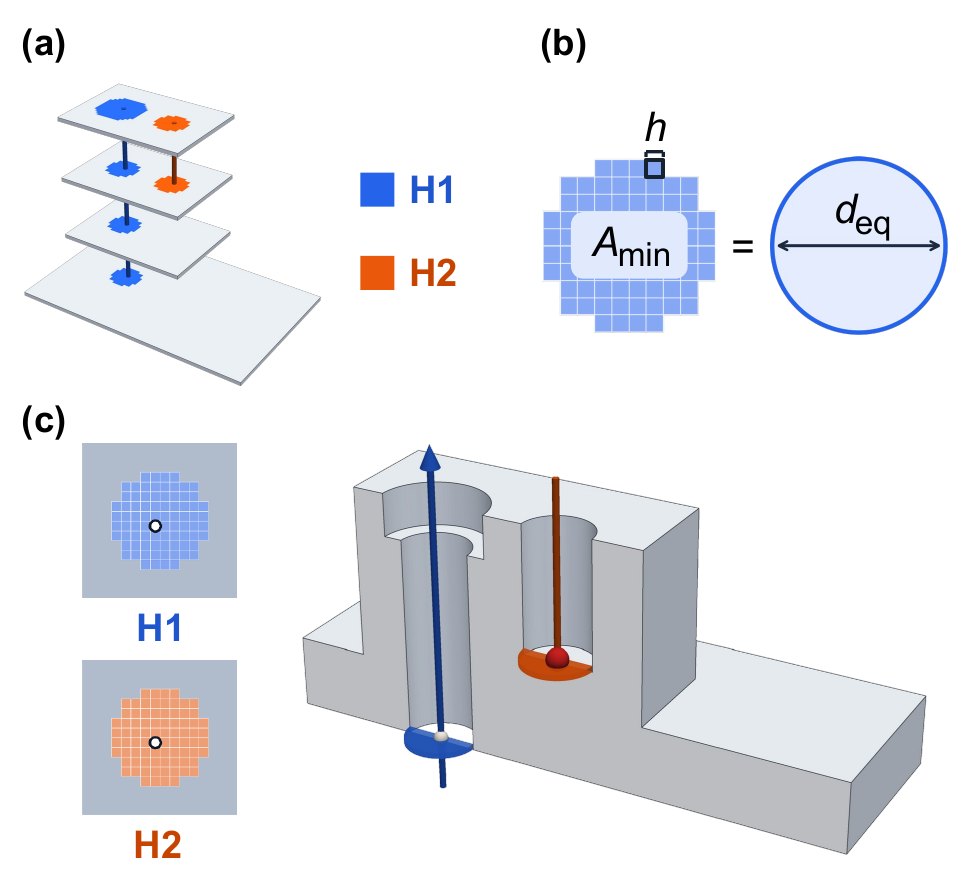}
\figurecaption{Schematic illustration of hole detection and equivalent diameter.
(a) Hole segments identified across cross-sections.
(b) An equal-area circle defining the equivalent diameter.
(c) Axial-line checking for through and blind holes.}
\label{fig:hole_detection}
\end{figure}

Whereas height measurements locate individual surfaces along the selected
axis, the hole detector checks whether a hole passes through the part
or ends within it. The tool first samples the input on a voxel grid and tracks
solid-enclosed empty regions across cross-sections perpendicular to each grid
axis, forming candidate hole segments (Figure~\ref{fig:contribution_overview}(d)
and Figure~\ref{fig:hole_detection}(a)). A segment continues only when an
empty region has a one-to-one overlap with a region in the next section.
Merging or splitting at intersections and branches ends the current segment
and starts new ones for subsequent checking. To suppress sampling artifacts
near curved surfaces, a candidate hole segment must occur in at least two consecutive
sections and span at least three voxels along each in-plane axis.

An axial-line check tests each remaining segment's continuity and end
conditions (Figure~\ref{fig:hole_detection}(b)). The tool selects an interior
point in the segment's smallest cross-sectional region and tests the voxels
along the corresponding axis. A line that remains empty to both sides of the
bounding box indicates a through hole (H1). A line that opens to the exterior
on one side and meets solid immediately beyond the other end indicates a
blind hole (H2). For each detected
segment, the equivalent diameter of its smallest cross-section is
(Figure~\ref{fig:hole_detection}(c))
\begin{equation}
 d_{\mathrm{eq}}=2\sqrt{A_{\min}/\pi},\qquad A_{\min}=n_{\min}h^2,
\end{equation}
where $A_{\min}$ is the smallest sampled area, $n_{\min}$ is its number of empty
pixels, and $h$ is the voxel spacing. We set $h=D/400$, where $D$ is the longest
side length of the axis-aligned bounding box, spanning 400 voxels. Aligned
segments remain separate because they may belong to different physical
holes. The hole detector may miss small holes or parts of curved and branching
holes, so the MLLM uses the table in Figure~\ref{fig:contribution_overview}(d)
with multiview images and cross-sections to interpret hole connections.

\subsection{Automatic partitioning for mechanical parts}
\label{sec:recursive_partitioning}

Automatic partitioning divides a mechanical part into regions for measurement
and interpretation during primitive-grid design. The MLLM proposes cuts using
multiview images, cross-sections, and height measurements. The tool checks each
proposal before updating the partition. The six-region base1 partition is
shown in Figure~\ref{fig:contribution_overview}(b).

\begin{figure}[t]
\centering
\includegraphics[width=0.8\linewidth]{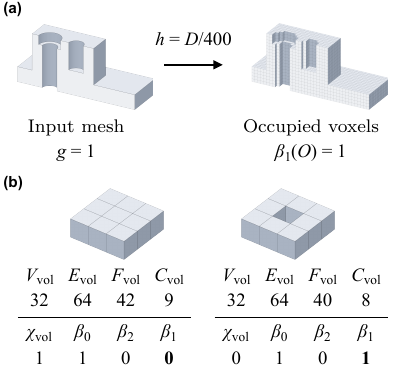}
\figurecaption{Voxel-based topology checking used in automatic partitioning.
(a) Cutaway views of the input geometry and its occupied-voxel representation.
(b) Topological counts for a voxel layer before and after removing its
central voxel.}
\label{fig:partition_topology}
\end{figure}

For cut evaluation, geometric tools voxelize the input mesh by ray tests on a
regular grid, as for the cross-sections in
Section~\ref{sec:feature_recognition}.  The occupied voxels form the solid $O$
(Figure~\ref{fig:partition_topology}(a)).  Partitioning starts with one region
covering the input. Each region is bounded by an axis-aligned clipping box, and
its topology is computed from the interior voxels.

The topology check uses the first Betti number $\beta_1$, the number of
independent loops in the voxelized volume~\cite{hatcher_algebraic_topology_2002}.
For a connected solid with a closed, orientable boundary and no enclosed
cavities, this equals the genus $g$ of the input surface. From the
Euler--Poincar\'e relation~\cite{hatcher_algebraic_topology_2002},
$\chi_{\mathrm{vol}}=\beta_0-\beta_1+\beta_2$, giving
\begin{equation}
 \begin{aligned}
 \beta_1(O) &= \beta_0(O)+\beta_2(O)-\chi_{\mathrm{vol}}(O),\\
 \chi_{\mathrm{vol}} &= V_{\mathrm{vol}}-E_{\mathrm{vol}}+F_{\mathrm{vol}}-C_{\mathrm{vol}},
 \end{aligned}
 \label{eq:partition_betti}
\end{equation}
where $\chi_{\mathrm{vol}}$ is the solid's Euler characteristic, $\beta_0$
counts solid components connected through faces, edges, or vertices, and
$\beta_2$ counts empty-space components enclosed by solid and connected
through faces. The quantities $V_{\mathrm{vol}}$, $E_{\mathrm{vol}}$,
$F_{\mathrm{vol}}$, and $C_{\mathrm{vol}}$ count unique vertices, edges,
faces, and voxel cells throughout the volume.

In the $3\times3\times1$ example in Figure~\ref{fig:partition_topology}(b),
removing the central voxel opens a through hole. This decreases
$F_{\mathrm{vol}}$ by two and $C_{\mathrm{vol}}$ by one, leaving
$V_{\mathrm{vol}}$ and $E_{\mathrm{vol}}$ unchanged. Accordingly,
$\chi_{\mathrm{vol}}$ changes from one to zero, so Equation~\eqref{eq:partition_betti}
gives $\beta_1=0$ before removal and $\beta_1=1$ after it.

Before evaluating cuts, the tools compare $\beta_1(O)$ with the input-mesh
genus $g$ to check for voxelization errors. Sampling starts at spacing $D/400$,
and if the counts differ, the tools refine the spacing to $D/600$ and then,
if needed, $D/900$, corresponding to 600 and 900 voxels along the longest
bounding-box side. Refinement stops when the counts agree or the finest
resolution is reached.

For each cut, the MLLM selects a region, grid axis, and approximate position,
typically near a step or width change. The tool keeps positions in empty gaps.
Otherwise, it snaps the plane to the nearest perpendicular planar surface
within $0.03D$. If none is available, it rejects the proposal and reports
nearby surface positions.

The plane divides the clipping box into two boxes, assigning each occupied
voxel exactly once. Both sides must contain occupied voxels. To avoid cutting
through a hole, the tool compares opposing empty positions in the adjacent
voxel layers and uses cross-sections along all three grid axes to distinguish
hole interiors from exterior space. It rejects cuts through solid-enclosed
empty regions. The tool also compares the topology of the selected region
with that of the two proposed regions. Let $O_i$ denote the occupied voxels
of the selected region and $O_i^-$ and $O_i^+$ those of the two proposed
regions. Their first Betti numbers must satisfy
\begin{equation}
 \beta_1(O_i^-)+\beta_1(O_i^+)=\beta_1(O_i),
\end{equation}
with all three counts computed on the same voxel grid. This preserves the total
number of independent loops across the cut.

The tool reports rejected proposals to the MLLM without changing the partition.
An accepted cut replaces the selected region with two new regions.
The MLLM can review the updated views and summaries and undo the latest cut
if needed. It may stop partitioning when the regions are sufficiently simple
or when no further valid cut is available.

After partitioning, the hole detector analyzes the full input geometry and
groups the hole records by region. Measurements for each partition region
describe its extent, planar surfaces, empty regions, and contacts with
neighboring regions. Contact area is estimated from shared voxel faces.
These summaries guide the MLLM's interpretation but do not prescribe grid
dimensions or primitive placement: a region may map to several primitives,
and neighboring regions may be considered together.

\subsection{Orientation selection and part identification for organic shapes}
\label{sec:organic_preparation}

The organic-shape route uses orientation selection and part identification
to prepare geometric references for primitive-grid design.
An unfavorable orientation can hide parts behind the body or make distinct
parts overlap in multiview images. The route therefore first selects an
up direction and then aligns the body with the horizontal grid axes.
For each adjustment, geometric tools generate candidate orientations, and
the MLLM chooses among them using the supplied views.

The MLLM selects from 18 candidate up directions
(Figure~\ref{fig:contribution_overview}(e)). Of these, 6 follow the positive and
negative directions of the three grid axes, and 12 lie at $45^\circ$ between
perpendicular axis directions. For each direction, the tools rotate the input
geometry about its bounding-box center to align that direction with the vertical
$+y$ direction.  The unchanged input orientation is included.  The MLLM compares
front and side views to judge whether the shape is upright.  A tilt that is
difficult to see in one view may be apparent in the other.  The MLLM is
instructed to choose a natural standing or resting orientation, such as a figure
supported by its feet or base. A four-legged animal does not need to have a
vertical torso. The unchanged orientation is preferred unless another candidate
orientation is clearly more upright.

An upright shape may still be misaligned with the horizontal grid axes.
The MLLM therefore selects a rotation about the vertical $y$-axis
to improve alignment with the horizontal grid axes.
A body aligned with the horizontal grid axes remains aligned after a
$90^\circ$ rotation. The tools therefore generate six candidate orientations
at $15^\circ$ intervals from $0^\circ$ to $75^\circ$.
Using front and top views, the MLLM selects the candidate orientation
in which the body appears most closely aligned with the $x$ and $z$ axes.
It judges the orientation of the main body rather than an individual limb.
Geometric tools apply the selected rotations to the input mesh by updating
its vertex coordinates while preserving mesh connectivity. The reoriented
input geometry is then used for subsequent observations and comparisons
with candidate polycube structures.

With the orientation fixed, the MLLM uses multiview images to identify body
parts such as limbs. Small surface details are excluded. When a part is unclear in the
multiview images, input cross-sections and geometric information provide
additional references. The MLLM records each part type's name, count, and
attachment location in a part list
(Figure~\ref{fig:contribution_overview}(f)).

\section{Primitive-grid design}
\label{sec:primitive_grid_design}

Using the geometric references established in Section~\ref{sec:geometric_preparation},
the MLLM selects grid dimensions and arranges Cube and THC primitives while
leaving other cells Empty. Figure~\ref{fig:contribution_overview}(g, h)
illustrates the primitive grid and the example cards that guide design for
mechanical parts. The resulting arrangement is passed to the construction and
feedback stages described in Section~\ref{sec:candidate_feedback}.

\subsection{Grid and primitive representation}
\label{sec:grid_design}

\begin{figure}[t]
\centering
\includegraphics[width=\linewidth]{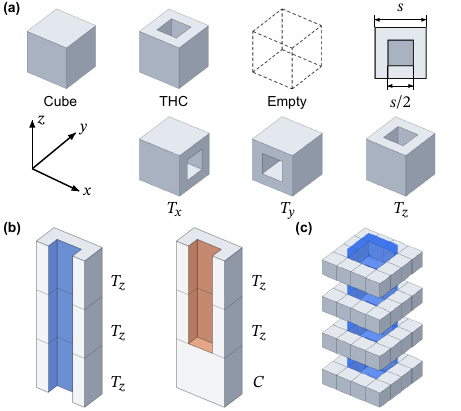}
\figurecaption{Grid and primitive representation.
(a) Grid-cell choices, THC orientations, and a top view of a THC showing the
hole dimensions.
(b) Through and blind holes (left and right, respectively) formed by aligned
primitives. $C$ denotes a solid Cube.
(c) Exploded view of the $4\times4\times4$ subcell representation of a
$T_z$ primitive. Gray indicates solid subcells, and blue indicates the empty
hole region.}
\label{fig:grid_primitive}
\end{figure}

Both preparation routes use a primitive grid of cubic cells, each containing a
Cube or a THC, or left Empty (Figure~\ref{fig:contribution_overview}(g)).  A
Cube fills the cell completely, whereas a THC contains a centered square through
hole surrounded by solid walls (Figure~\ref{fig:grid_primitive}(a)).  For a
grid-cell width $s$, the hole width is $s/2$.  An Empty cell contains no solid
material and is shown with a dashed outline. The primitive grid uses the same
axis directions as the input geometry after any orientation adjustment.  The
symbols $T_x$, $T_y$, and $T_z$ denote THC primitives with holes parallel to the
$x$, $y$, and $z$ axes, respectively.

The primitives can be combined to represent through holes and blind holes.
Their placement and orientation determine how the holes connect and
where they end. Figure~\ref{fig:grid_primitive}(b) illustrates a through
hole formed by three $T_z$ primitives stacked along the $z$-axis.
Replacing the bottom THC with a Cube closes one end while leaving the
other open, forming a blind hole. Both structures are cut open along
the hole axis to show their interiors, and the thin lines mark grid-cell
boundaries.
Holes can also be formed by arranging Cube primitives around Empty grid
cells. These Empty cells represent the hole interior, while the surrounding
Cube primitives form its walls.

The solid walls and hole interiors of these primitive arrangements are
represented using $4\times4\times4$ cubic subcells per grid cell, each marked
solid or empty. The centered hole in a THC has width $s/2$, leaving walls $s/4$
thick. With uniform, equally-sized cubic subcells, four subdivisions per axis
are the minimum needed to align the subcell boundaries exactly with the hole
walls for all three THC orientations.  All subcells are solid for Cube and empty
for Empty.  In a $T_z$ primitive, a centered $2\times2$ group is empty in each
of the four $z$ layers, forming a through hole in the grid cell
(Figure~\ref{fig:grid_primitive}(c)). The layers are separated only for
display. Gray denotes solid subcells, while blue highlights the empty hole
region.  For $T_x$ and $T_y$, the same pattern is aligned with the corresponding
hole axis. All grid cells use the same subdivision, so subcells align along
shared faces. Geometric tools compare the solid and empty regions on either side
to check how neighboring primitives connect.  The subcell patterns are combined
according to the primitive arrangement to represent the solid and empty regions
of the entire candidate polycube structure.  Geometric tools use this
representation to compute cross-sections and check contacts and topology.

For organic shapes, the MLLM can additionally assign part names to
occupied grid cells. Several grid cells can share a name, such as ear
or head, independently of their primitive-type labels.
Naming both an ear and its supporting head region allows geometric tools
to report face contacts between the two named cell groups.
The MLLM compares these reports with the expected connections in the
part list.

\subsection{Design guidance for primitive arrangements}
\label{sec:layout_examples}

\begin{figure}[t]
\centering
\includegraphics[width=\linewidth]{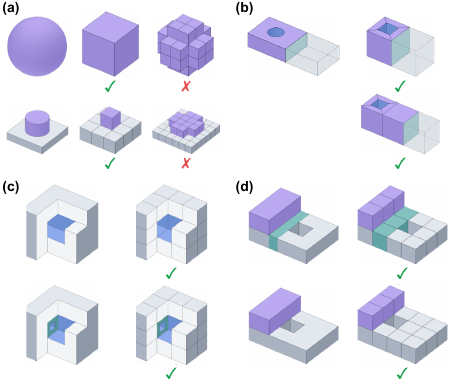}
\figurecaption{Design principles from the four mechanical-part example cards.
(a) Cuboidal representation of curved or raised regions (purple).
(b) Alternative representations of a region with a hole. Purple marks the
region, blue the hole, and light teal the interface.
(c) Hole-to-channel junctions with and without a shoulder. Blue marks the hole
and slot walls, and teal the shoulder.
(d) Hole openings beside raised regions with and without a separating surface.
Purple marks the raised region, and teal the separating surface.}
\label{fig:example_guided}
\end{figure}

The MLLM uses geometric observations to choose primitive types, orientations,
and positions. For mechanical parts, the four example cards in
Figure~\ref{fig:example_guided} guide these choices without prescribing the
grid dimensions or primitive arrangement. A Cube or a group of Cubes can
represent a curved solid without holes or branches, such as a cylindrical
boss, while preserving its connection to the rest of the part
(Figure~\ref{fig:example_guided}(a)). For a region with a hole, the MLLM can
use a single THC or a THC combined with Cubes, provided that the arrangement
keeps the hole open and preserves the interface with the neighboring region
(Figure~\ref{fig:example_guided}(b)).

The choice of primitives also depends on how a hole meets adjacent features.  At
a hole-to-channel junction, a THC can represent a shoulder on all four sides of
the hole (Figure~\ref{fig:example_guided}(c)). Where the hole wall continues
directly into the channel, however, the end face of a THC would introduce an
unintended shoulder. In this case, Empty grid cells represent the hole and
surrounding Cubes preserve the direct wall connection.  For a hole beside a
raised region, the arrangement preserves any surface separating the hole opening
from the raised face without introducing a wall where the two meet directly
(Figure~\ref{fig:example_guided}(d)). It also preserves whether the raised face
extends beyond the hole opening or ends at its edge.

In the organic-shape route, no example cards are supplied. Instead,
the oriented multiview images and the part list from
Section~\ref{sec:organic_preparation} guide grid design. The MLLM
allocates cells to the body and the identified body parts, preserving their
attachment locations and the gaps between separate parts.

\section{Construction and feedback-guided correction}
\label{sec:candidate_feedback}

Geometric tools construct a candidate polycube structure from the proposed
primitive arrangement and check it for defects. The MLLM uses program feedback
and visual comparison to revise the arrangement when needed. It then selects
a candidate polycube structure for final geometric verification
(Figure~\ref{fig:contribution_overview}(i--o)).

\subsection{Construction of candidate polycube structures}
\label{sec:primitive_expansion}
\label{sec:candidate_construction}

Following primitive-grid design, geometric tools validate the MLLM's proposed
arrangement before constructing a candidate polycube structure. They check
that grid dimensions are positive, the cell count is within the allowed limit,
coordinates are integer-valued and within bounds, labels belong to
Cube, Empty, $T_x$, $T_y$, or $T_z$, and specified cell groups do not overlap.
For local revisions, the labels to be replaced must also match the existing
ones. Failed checkings are reported to the MLLM for revision.

\begin{figure}[t]
\centering
\includegraphics[width=\linewidth]{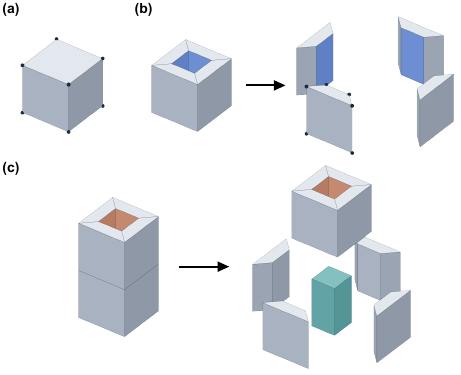}
\figurecaption{Polycube construction from grid primitives.
(a) A Cube represented by one block.
(b) A THC (left) decomposed into four blocks around its hole (right).
(c) A Cube closes one end of a THC hole (left). The exploded view (right)
shows the THC above the Cube's four surrounding blocks and its teal central
solid block.}
\label{fig:polycube_construction}
\end{figure}

From a valid arrangement, the tools build two representations. The subcell
representation uses $4\times4\times4$ subcells per grid cell to record solid
and empty regions (Section~\ref{sec:grid_design} and Figure~\ref{fig:grid_primitive}(c)).
This representation supports cross-sections and contact and topology checkings. The block
representation consists of eight-vertex blocks for VTK export
(Figure~\ref{fig:polycube_construction}) and is constructed directly from the
primitives, not from the subcells.

A Cube normally contributes one block (Figure~\ref{fig:polycube_construction}(a)).
A THC's cross-section perpendicular to its hole axis is divided into four
quadrilaterals by connecting corresponding corners of the outer square and
hole. Extruding these quadrilaterals along the hole axis yields four blocks
that preserve the THC's outer shape and through hole
(Figure~\ref{fig:polycube_construction}(b)). When a Cube adjoins a THC along
the hole axis, it closes that end of the hole. To match the THC's end-face
division, the Cube is split into four surrounding blocks and one central
solid block (Figure~\ref{fig:polycube_construction}(c)). Consecutive Cubes
along the same axis receive the same split, up to an Empty cell, the grid
boundary, or another THC.

The current rules do not guarantee matching face divisions where subdivisions
along different axes meet within a Cube or at a THC with a different hole
direction. Since topology checkings use the subcell representation, they do
not assess block-interface compatibility, which requires a separate check
before downstream meshing.

The tools also build a surface mesh from exposed primitive faces and hole
walls, then generate paired views for comparison with the input. After each
revision, the tools store the revised candidate polycube structure separately
with its feedback.

\subsection{Inspection and feedback-guided correction}
\label{sec:agent_interaction}
\label{sec:program_feedback}
\label{sec:candidate_inspection}

Inspection combines program checking with visual comparison. For each
candidate polycube structure, geometric tools use the voxelized surface mesh
to identify solid components, enclosed cavities, and edge-only contacts. If
the boundary is valid, they compare its genus with that of the input. A
mismatch can indicate a missing or additional through hole. The tools use
the subcell representation (Figure~\ref{fig:grid_primitive}(c)) to locate
point-only contacts and report the affected cells and directions. Examples
of this feedback appear in Figure~\ref{fig:contribution_overview}(j) and (m).

For visual comparison, the tools generate paired multiview images of the
input geometry and the candidate polycube structure from matching directions.
They use axis-aligned and oblique views for mechanical parts and six
axis-aligned views for organic shapes (Figure~\ref{fig:contribution_overview}(k) and (n)).
Each geometry is scaled independently while preserving its proportions.
Comparing several views helps the MLLM identify features, contacts, and gaps
that may be hidden in a single view. It assesses features and connections
using the design principles in Section~\ref{sec:layout_examples} and can
request enlarged views of local regions.

For mechanical parts, paired cross-sections also reveal internal features and
connections. The MLLM selects cutting planes perpendicular to the same grid
axis. It positions them independently to expose the same feature, using input
coordinates for the original mesh and grid-cell widths for the candidate
polycube structure. It then compares wall continuity, hole ends, exterior
openings, height changes, shoulders, and separating surfaces. A longitudinal
cross-section must pass through a hole's interior to show where it ends.
A section through only a THC wall cannot reveal the hole. These comparisons
can expose local differences even when both geometries have the same genus.

For organic shapes, the MLLM compares the part counts and attachments visible
in the oriented views with those recorded in the part list
(Figure~\ref{fig:contribution_overview}(f)). It also inspects the gaps between
parts. The tools report face contacts between named cell groups representing
different parts (Figure~\ref{fig:contribution_overview}(m)). The MLLM compares
these contacts with the expected connections to identify missing or merged
parts and incorrect attachments.

To decide whether to revise the primitive arrangement, the MLLM compares the
observations and program feedback with the design requirements in
Section~\ref{sec:layout_examples}. If a feature remains unclear, it requests
a targeted observation before making a change. For an edge-only contact
between diagonally adjacent primitives, geometric tools can evaluate local
changes without applying them. Filling a neighboring Empty cell with a Cube
may create a face connection, while removing a primitive involved in the
contact may eliminate the unwanted connection. The tools can also test a THC
in an Empty cell if both neighboring positions along its hole axis are Empty
or outside the grid.

For each alternative, the tools report the resulting component, cavity, and
contact counts and indicate whether the boundary is valid. They report genus
only for a valid boundary. Filling a cell can close a required opening,
while removing a primitive can break a required solid connection. The MLLM
weighs these consequences against observations of the input geometry and may
choose an evaluated alternative or devise another correction.
After the MLLM edits selected cells or redesigns the grid to accommodate a
missing feature, the tools rebuild the structure for inspection. The MLLM may
submit any inspected candidate polycube structure, including the initial one,
with its feedback for final geometric verification.

\subsection{Final geometric verification and termination}
\label{sec:geometric_verification}

Before final geometric verification, the tools confirm that the selected
candidate polycube structure was successfully constructed and remains
unchanged. If the selection is invalid, they list the available candidate
polycube structures and give the MLLM one further selection attempt. No
result is accepted if the selection remains unresolved, construction is
interrupted, the MLLM judges the result incomplete, or a turn or context
limit stops the attempt.

Once the selection is confirmed, the tools perform topology and local
boundary checking (Figure~\ref{fig:contribution_overview}(o)). The criteria
apply to connected solids with closed, orientable boundaries and no enclosed
cavities. Both through holes and blind holes are permitted
(Figure~\ref{fig:grid_primitive}(b)). Both types of checking use the subcell
representation shown in Figure~\ref{fig:grid_primitive}(c).

\begin{figure}[t]
\centering
\includegraphics[width=\linewidth]{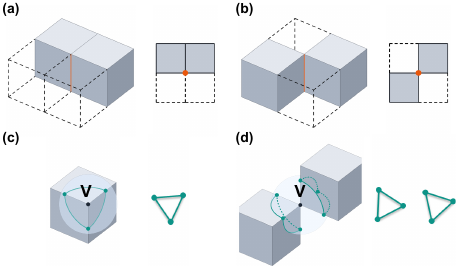}
\figurecaption{Local edge and vertex checking on the subcell representation.
(a) Face-adjacent subcells with a cross-section perpendicular to the checked edge.
(b) An edge-only contact with the corresponding cross-section.
(c) A subcell corner (left) and its single-cycle link graph (right).
(d) A point-only contact (left) and its link graph with disconnected cycles
(right).}
\label{fig:edge_vertex_check}
\end{figure}

Edge checking examines the four subcells around each edge. Face-adjacent
solid subcells share a face (Figure~\ref{fig:edge_vertex_check}(a)), but
two diagonally opposite solid subcells with the other two empty form an
edge-only contact and fail the checking (Figure~\ref{fig:edge_vertex_check}(b)).
At each boundary vertex $V$, the eight surrounding subcells determine the
incident boundary faces. Their intersections with a small sphere centered
at $V$ form a link graph whose edges are the resulting arcs and whose nodes
are the arc endpoints. For a valid boundary, the graph must form a single
closed cycle with two edges meeting at each node
(Figure~\ref{fig:edge_vertex_check}(c)). Multiple disconnected cycles indicate
a point-only contact (Figure~\ref{fig:edge_vertex_check}(d)). These local
checkings detect contacts that component and genus counts alone can miss.

For global topology checking, the tools group subcells of the same state by
face adjacency. The solid subcells must form one face-connected component.
An empty component disconnected from the exterior is an enclosed cavity
and is not permitted. If these conditions and the local boundary criteria
are met, the tools compute the boundary genus using Equation~\eqref{eq:genus}.
It must match the genus of the input geometry.

If any final checking fails, the attempt ends without an accepted result.
Otherwise, the tools return the accepted polycube structure with its
verification report. The structure serves as the parametric domain for
all-hex control mesh generation and volumetric spline construction.

\section{Results and discussion}
\label{sec:results}

This section reports agent-guided polycube construction results for
mechanical parts and organic shapes, analyzes feature representation and
feedback-guided correction, and presents all-hex control meshes and
IGA results.

\subsection{Input geometries and experimental settings}
\label{sec:experimental_settings}

We evaluate Agent-Polycube on 44 input geometries from the dataset released
by Gao et al.~\cite{gao2019} and \emph{Nightmare of
polycubes}~\cite{mestrallet2026nightmare}, a collection of challenging shapes
for polycube-based hex meshing.
Of these, 32 are processed through the
mechanical-part route and 12 through the organic-shape route.
The genus values of the mechanical-part models range from 0 to 176,
while those of the organic-shape models range from 0 to 4.

The current implementation deploys
NVFP4-quantized Qwen3.8-Flash-Next locally through SGLang on a single
NVIDIA RTX PRO 6000 Blackwell GPU with 96 GB of memory. In this
configuration, both routes enable
thinking mode and use a sampling temperature of 1.0, nucleus sampling
with $p=0.95$, and a top-$k$ value of 20. The minimum-probability threshold
and presence penalty are 0. Images are downsampled when necessary
so that their longest edge does not exceed 1,344 pixels. Visual-token
counts are estimated using the configured Qwen-VL patching scheme.

We limit the context length, response length, and number of agent turns.
Partitioning and orientation selection use a context limit of
131,072 tokens and a maximum output of 32,768 tokens per response.
Part identification and grid design use a context limit of 204,800 tokens
and a maximum output of 98,304 tokens per response. The response limit
includes reasoning tokens and is reduced when less space remains in
the context. Partitioning, part identification, and grid design each
allow up to 40 agent turns. Each turn consists of one MLLM response,
which may request several observations or operations. Each of the two
orientation selections instead uses a single response. If the final selection
of a candidate polycube structure is invalid, the MLLM receives one further
opportunity to select.
The interaction can continue for up to 40 additional agent turns using
the existing history, with earlier tool calls still counted toward
their limits.

For mechanical parts, partitioning and grid design each allow up to 20 requests
in total for cross-sections and height measurements. Partitioning also allows up
to 16 proposed cuts and grid design up to 10 paired cross-section requests. For
organic shapes, part identification and grid design share a limit of 20 input
cross-section requests. An input cross-section request covers up to three
positions along one grid axis. A paired cross-section request covers up to three
input positions, each paired with one in the candidate polycube. Both routes
allow up to eight construction attempts and three enlarged views of local
regions during grid design.

\subsection{Polycube structures for mechanical parts and organic shapes}
\label{sec:result_collection}

\begin{figure}[!t]
\centering
\includegraphics[width=\linewidth,height=0.92\textheight,keepaspectratio]{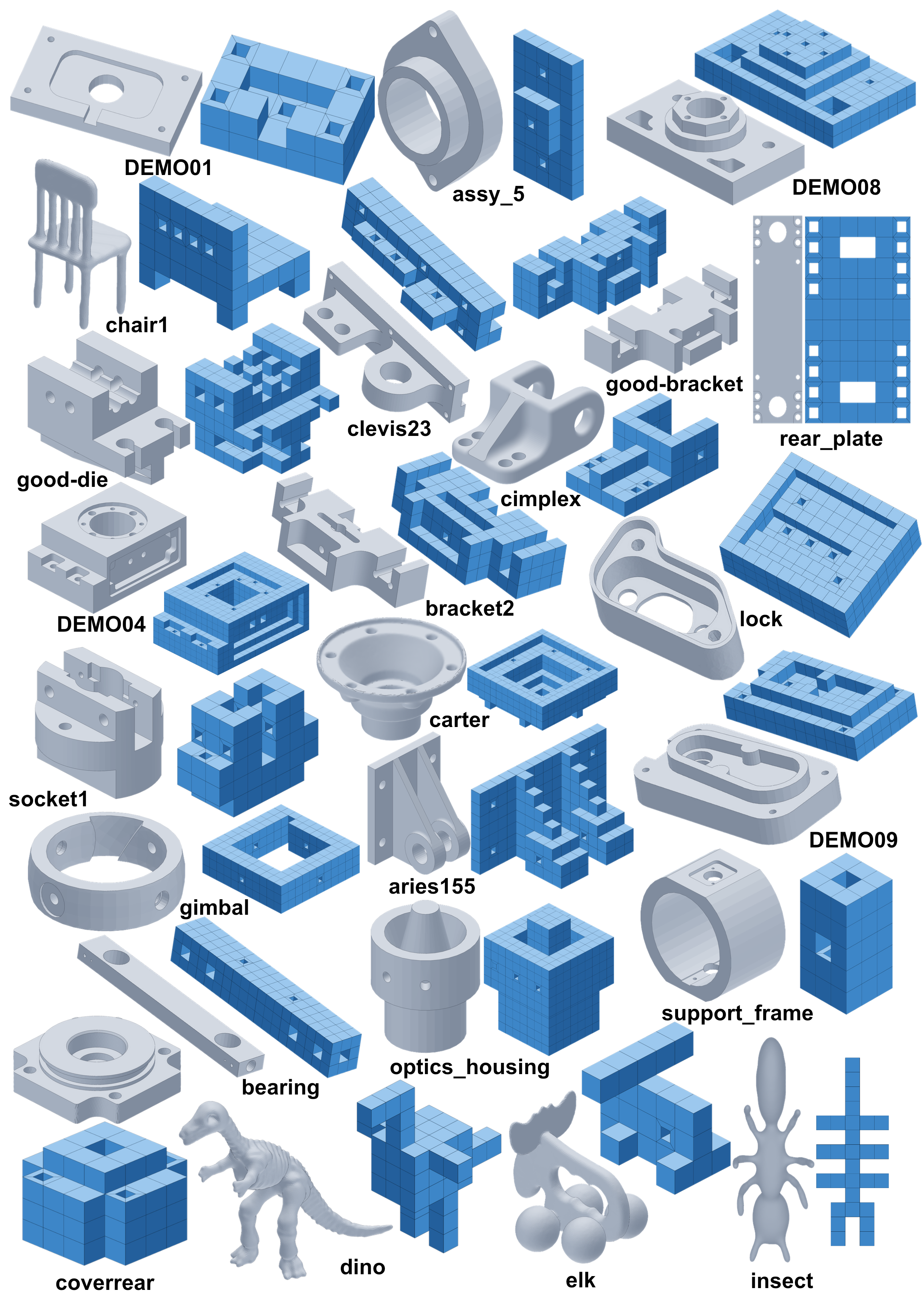}
\figurecaption{Results for the 24 models from the mechanical-part and organic-shape
  routes. For each model, the input geometry and one selected candidate polycube
  structure are shown. The model names identify each corresponding pair.}
\label{fig:selected_results}
\end{figure}

The agent generated 101 candidate polycube structures for the 44 models,
including 68 from the mechanical-part route and 33 from the organic-shape route,
with one to three structures per model.  All 101 structures passed the final
geometric verification described in Section~\ref{sec:geometric_verification},
satisfying its topology and local boundary requirements.
Figure~\ref{fig:selected_results} shows results for 24 models.
Supplementary Figures~S1--S4 provide all 101 candidate polycube structures.

Supplementary Tables~S1 and~S2 report per-model structure sizes and token
counts. Supplementary Tables~S3 and~S4 summarize partition references, input
genus, pre-processing times, and grid-design statistics.
Across mechanical-part runs, grid design took 2.6--31.0 min (6--28 agent
turns and 11--43 tool calls). For organic shapes, grid design and part
identification together took 1.3--19.3 min (5--18 turns and 4--16 tool calls).

\subsection{Feature representation and feedback-guided correction}
\label{sec:capability_analysis}

The candidate polycube structures in Section~\ref{sec:result_collection}
and Supplementary Figures~S1--S4 vary in feature and connection representation.
The following examples show how geometric observations and feedback inform
primitive selection and revision.

\subsubsection{Feature representation and layout variation}

The 3002 and hanger results illustrate two ways to represent curved features
with grid-aligned primitives: cuboidal regions approximate the cylindrical
bosses in 3002, while stepped arrangements represent the curved connection
between the hole-bearing ends of hanger (Supplementary Figures~S1(a) and~S3(a)).
The results also vary across runs for the same input geometry. In all three
DEMO04 runs, the input is divided into two regions, yet the resulting candidate
polycube structures contain 236, 1,067, and 325 occupied grid cells, respectively
(Supplementary Tables~S1 and~S3).

Feature omissions can occur despite successful final geometric verification.
The candidate polycube structures for carter differ at the upper plate. The one
shown in Figure~\ref{fig:selected_results} represents the central recess,
whereas the second has a flat upper plate with small holes
(Supplementary Figure~S1(b)). Of the three candidate polycube structures for
insect, only the second omits the gap between the lower limbs
(Supplementary Figure~S4(b)). These
examples show that verified topology and local boundaries do not guarantee
that every input feature is represented.

\subsubsection{Hole interpretation and primitive selection}

\begin{figure}[!htbp]
\centering
\includegraphics[width=\linewidth]{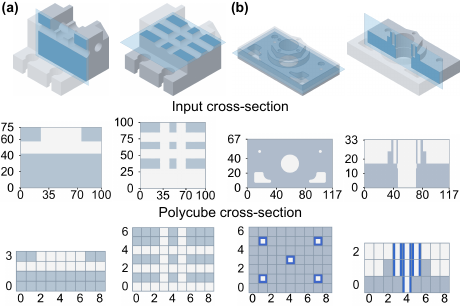}
\figurecaption{Cross-sections of (a) base1 and (b) DEMO08. In each column,
the top, middle, and bottom rows show the cutting plane on the 3D input
model, the input cross-section, and the corresponding polycube cross-section,
respectively. (a) The hole-to-channel junction (left) and a level above the
central plate where nine solid regions are visible (right).
(b) The plate-level openings (left) and the central through hole and two
blind holes (right). Horizontal distances in the DEMO08 input cross-sections
are measured from a common left boundary. Blue indicates solid THC walls
in the polycube cross-sections.}
\label{fig:paired_cross_sections}
\end{figure}

In cheese and cheese3, repeated grid patterns represent the hole arrays
(Figure~\ref{fig:cad_to_iga_results}). In base1, where a tower hole meets an open channel,
the cross-sections show the hole wall continuing directly into the channel
floor (Figure~\ref{fig:paired_cross_sections}(a)). The candidate polycube structure
represents this junction with Cube primitives surrounding Empty grid cells.
Together, the input and polycube cross-sections show the four tower holes,
open-topped channels, and outer notches, with solid regions shaded dark and
empty regions shown in white.

In DEMO08 (Figure~\ref{fig:paired_cross_sections}(b)), input cross-sections and
measured hole-bottom heights resolve the preliminary hole classifications.  The
transverse sections show five plate-level openings in both geometries.  A
longitudinal section through two upper holes reveals their closed bottoms, and
measurements place all four bottoms at the same height. These observations
support interpreting the five plate-level holes as through holes and the four
upper holes as blind holes. Accordingly, three aligned $T_z$ primitives form the
central through hole across the plate and stepped boss, while each other
plate-level hole uses one $T_z$. Each upper blind hole is represented by two
aligned $T_z$ primitives and a Cube below them to close the hole at the plate
(Section~\ref{sec:grid_design}).

\subsubsection{Feedback-guided correction and verification}

\begin{figure}[!htbp]
\centering
\includegraphics[width=\linewidth]{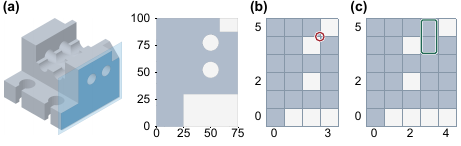}
\figurecaption{Restoration of a separating wall in base1. (a) Location of the cutting
plane and the corresponding input cross-section. (b) Initial candidate polycube structure (134 Cube primitives), with
the edge-only contact circled. (c) Revised candidate polycube structure
(154 Cube primitives), with the restored wall outlined after adding a grid
layer along the $z$-axis.}
\label{fig:base1_correction}
\end{figure}

Figure~\ref{fig:base1_correction} shows how a missing wall was restored in a
separate base1 run. The initial candidate polycube structure has 134 Cube primitives on a $9\times6\times4$
grid. Its genus of 4 matches the input, but it has eight edge-only contacts
that fail the local boundary criteria (Section~\ref{sec:geometric_verification}).
Visual inspection locates missing walls between rear tower holes and adjacent
notches. The revision adds a $z$-axis grid layer with 20 Cube primitives and
34 Empty cells, yielding 154 Cube primitives on a $9\times6\times5$ grid. The
new layer restores the separating wall while keeping the holes and notches
open.

\subsection{All-hex control meshes and IGA applications}
\label{sec:control_mesh}

\begin{figure*}[!t]
\centering
\includegraphics[width=\linewidth]{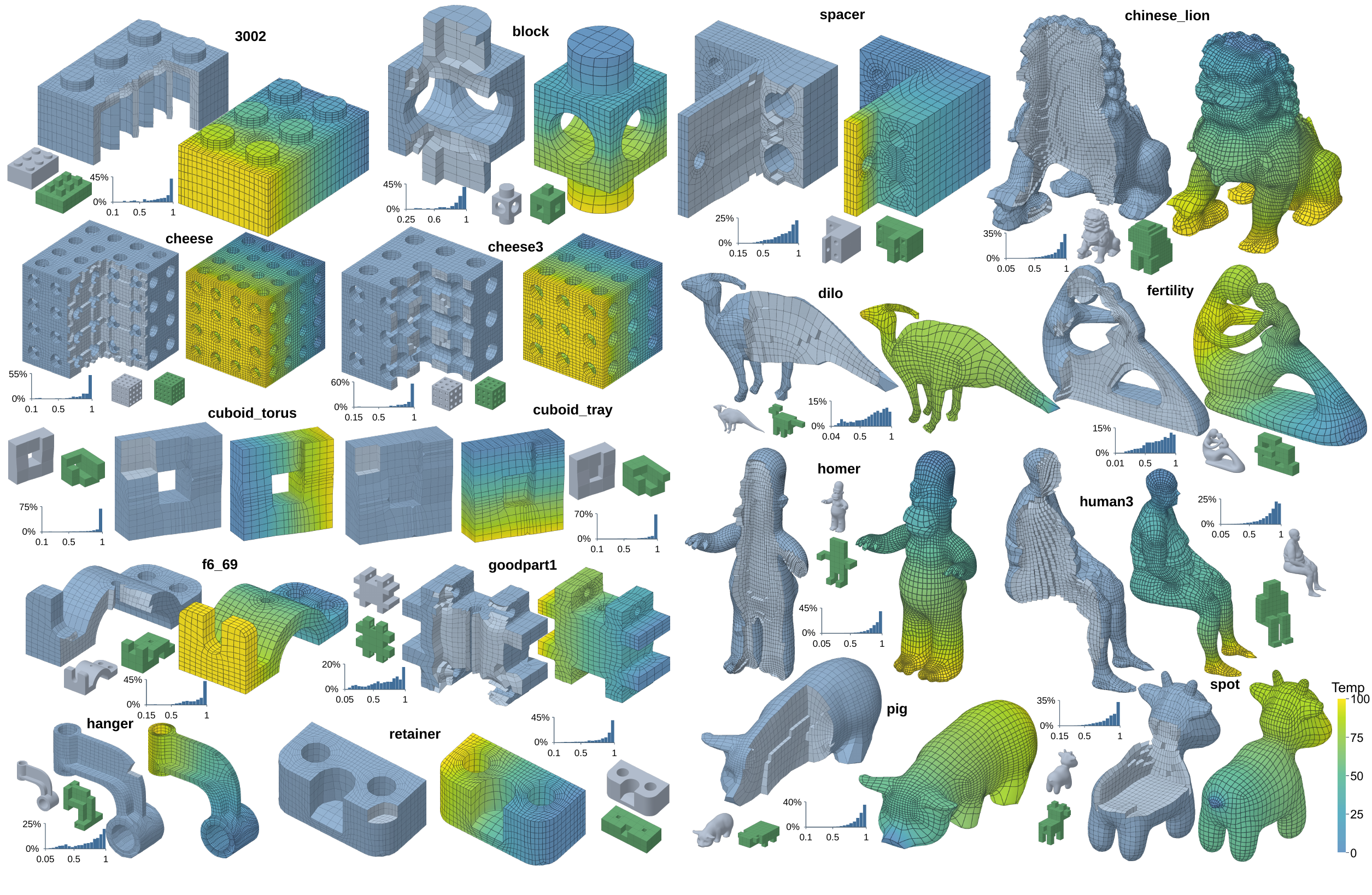}
\figurecaption{Input geometries, generated polycube structures, all-hex control
meshes with some elements removed to reveal the mesh interiors, scaled
Jacobian histograms, and volumetric splines with IGA results for 18 selected
models. On the color bar, Temp is short for temperature.}
\label{fig:cad_to_iga_results}
\end{figure*}

Following the CAD-to-IGA
methods~\cite{yu_dl-polycube_2025,yu_ddpm-polycube_2026,yu_eddpm-polycube_2026},
we use the generated polycube structures as parametric domains for all-hex
control mesh generation and volumetric spline construction.
Figure~\ref{fig:cad_to_iga_results} shows the polycube structures, control
meshes, mesh-quality results, and IGA results.  To generate the control mesh, we
first establish a correspondence between the polycube boundary and the input
surface~\cite{yu2020hexgen,yu_dl-polycube_2025}.  Subdivision of the polycube
blocks then sets the mesh resolution and defines the mesh vertices and element
connectivity. The resulting boundary vertices are mapped to the input surface
using this correspondence, while interpolation determines the positions of
vertices on internal interfaces and in the interior.

The initial all-hex control mesh may contain distorted elements. We
therefore apply pillowing, smoothing, and
optimization~\cite{yu2020hexgen,yu_dl-polycube_2025}. Pillowing introduces
a boundary layer, and smoothing adjusts vertex positions while preserving
geometric features. Optimization improves the scaled Jacobian by minimizing
an energy function that combines geometric fitting and element-shape terms.
The quality of the resulting all-hex control meshes
is assessed using the scaled Jacobian.
The scaled Jacobian histograms in Figure~\ref{fig:cad_to_iga_results}
show that most hex elements are concentrated toward the higher end of
the quality range.

The improved all-hex control meshes are used to construct volumetric splines
with TH-spline3D~\cite{wei17a,yu2020hexgen}. B\'{e}zier elements that preserves
sharp edges with angles \(\le 120^\circ\) are then extracted for
IGA~\cite{yu2020hexgen}. The three-dimensional steady-state heat-conduction
equation without internal heat sources, \(-\nabla \cdot (k \nabla T) = 0\), is
solved on these spline basis functions with \(k = 1.0\) for a homogeneous,
isotropic material. Boundary conditions are applied automatically: the longest
bounding-box axis is selected as the heat-transfer direction, control points
within 3\% of its minimum end are fixed at \(T = 100.0\), those within 3\% of
its maximum end are fixed at \(T = 0.0\), and all remaining surfaces are
adiabatic. The stiffness matrix is assembled using \(3 \times 3 \times 3\)
Gaussian quadrature, and the control-point temperatures are computed with a
conjugate gradient solver.  The resulting temperature field on the outer spline
surface varies gradually from 100 in the yellow region to 0 in the blue region.

\subsection{Limitations}
\label{sec:limitations}

The current verification criteria apply to connected solids with closed,
orientable boundaries and no enclosed cavities. The criteria would need revision for
geometries with multiple disconnected solid components or enclosed cavities.
Within this scope, the main limitations concern geometric interpretation,
downstream meshing, construction cost, and the lack of feedback between
polycube design and hex-mesh quality assessment.

First, geometric interpretation depends on input preparation and MLLM
decisions. The user selects the route, and mechanical-part partitioning
assumes that the input's main planar directions align with the grid axes.
For organic shapes, the MLLM selects from a finite set of candidate
orientations, and some parts may remain obscured. Voxel refinement checks
agreement between the first Betti number and input genus, but matching global
counts does not ensure that every local feature is resolved. The hole detector
may also omit small holes or portions of curved or branching holes.
Visual inspection and feedback provide
additional evidence, but the MLLM may still select views that hide relevant
features or misidentify parts. As the examples in
Section~\ref{sec:capability_analysis} demonstrate, a candidate polycube
structure can pass final geometric verification while omitting a local
feature. Topology and local boundary checking therefore do not alone ensure
feature preservation.

Second, downstream meshing requires block-interface compatibility and
quality assessment beyond final geometric verification. The block-division
rules in Section~\ref{sec:primitive_expansion} handle THC--Cube interfaces
along a single hole axis, but do not generally resolve divisions that intersect
within a Cube or meet a THC with a different hole direction.
The downstream procedures improve hex mesh quality and evaluate it using
the scaled Jacobian, but these results are
not fed back to the MLLM to revise primitive arrangements or select a
different candidate polycube structure. Matched downstream comparisons
are also needed to assess how polycube design affects mapping quality,
hex mesh quality, and IGA accuracy.

Third, polycube construction can be time-consuming because it requires
repeated MLLM inference. Including earlier responses, reasoning, and tool
outputs in later inputs increases cumulative token use. Limits on agent
turns, context length, and tool calls
restrict further inspection and correction. Reaching the agent-turn or
context limit can leave an attempt incomplete. A failed final geometric
verification also ends the attempt without another automatic correction cycle.

Fourth, mapping the polycube surface onto the input triangular mesh while
guaranteeing mesh quality remains a challenging
problem~\cite{tong2025mchex,tong2026element,tong2026planar}.  Although more
detailed polycubes have been associated with lower mapping distortion and higher
final mesh quality~\cite{tong2025fast,tong2026hexopt}, no quantitative criterion
is available to select the level of detail. The observed local fitting issues
may reflect coarse input resolution, projection, smoothing, or the absence of
local spline refinement. The individual effects of these factors and potential
remedies remain to be evaluated. In addition, when incident polycube faces have
exactly opposite normals, padding cannot guarantee a positive Jacobian. Such
locations require an additional surface checking after polycube generation
\cite{tong2024hybridoctree}.

\section{Conclusion and future work}
\label{sec:conclusion}

This paper presents Agent-Polycube, a novel MLLM-guided method for designing
polycube structures from geometric observations. The mechanical-part and
organic-shape routes provide different references for grid design, while
geometric tools construct and check candidate polycube structures and the MLLM
uses visual and program feedback to guide revisions before final geometric
verification.

For 44 input geometries, the agent generated 101 candidate polycube structures,
all of which passed final topology and local boundary checking. In the cases
examined, cross-sections and measurements clarified hole types and connections,
while feedback on detected contacts helped the MLLM revise the primitive
arrangement. The generated structures also
served as parametric domains for all-hex control mesh generation, volumetric
spline construction, and IGA using CAD-to-IGA methods.

Future work will improve route selection, orientation alignment, and the
observation of small or obscured features, and extend verification to solids
with multiple components or enclosed cavities. Other priorities include
extending the block-subdivision rules to ensure compatibility at multi-axis
junctions and using hex-mesh quality feedback to guide the MLLM in revising
and selecting candidate polycube structures. A further goal is to reduce
polycube construction time and token use.

\section*{Code availability}
The source code for Agent-Polycube will be available upon acceptance.

\bibliography{paper4}

\begin{thebibliography}{53}
\expandafter\ifx\csname natexlab\endcsname\relax\def\natexlab#1{#1}\fi
\providecommand{\url}[1]{\texttt{#1}}
\providecommand{\href}[2]{#2}
\providecommand{\path}[1]{#1}
\providecommand{\DOIprefix}{doi:}
\providecommand{\ArXivprefix}{arXiv:}
\providecommand{\URLprefix}{URL: }
\providecommand{\Pubmedprefix}{pmid:}
\providecommand{\doi}[1]{\href{http://dx.doi.org/#1}{\path{#1}}}
\providecommand{\Pubmed}[1]{\href{pmid:#1}{\path{#1}}}
\providecommand{\bibinfo}[2]{#2}
\ifx\xfnm\relax \def\xfnm[#1]{\unskip,\space#1}\fi
%Type = Article
\bibitem[{Benzley et~al.(1995)Benzley, Perry, Merkley, Clark and
  Sjaardama}]{benzley1995comparison}
\bibinfo{author}{Benzley, S.E.}, \bibinfo{author}{Perry, E.},
  \bibinfo{author}{Merkley, K.}, \bibinfo{author}{Clark, B.},
  \bibinfo{author}{Sjaardama, G.}, \bibinfo{year}{1995}.
\newblock \bibinfo{title}{A comparison of all hexagonal and all tetrahedral
  finite element meshes for elastic and elasto-plastic analysis}.
\newblock \bibinfo{journal}{4th International Meshing Roundtable}
  \bibinfo{volume}{17}, \bibinfo{pages}{179--191}.
%Type = Article
\bibitem[{Br{\"u}ckler et~al.(2022)Br{\"u}ckler, Bommes and
  Campen}]{bruckler2022volume}
\bibinfo{author}{Br{\"u}ckler, H.}, \bibinfo{author}{Bommes, D.},
  \bibinfo{author}{Campen, M.}, \bibinfo{year}{2022}.
\newblock \bibinfo{title}{Volume parametrization quantization for hexahedral
  meshing}.
\newblock \bibinfo{journal}{ACM Transactions on Graphics} \bibinfo{volume}{41},
  \bibinfo{pages}{1--19}.
%Type = Article
\bibitem[{Br{\"u}ckler et~al.(2024)Br{\"u}ckler, Bommes and
  Campen}]{bruckler2024integer}
\bibinfo{author}{Br{\"u}ckler, H.}, \bibinfo{author}{Bommes, D.},
  \bibinfo{author}{Campen, M.}, \bibinfo{year}{2024}.
\newblock \bibinfo{title}{Integer-sheet-pump quantization for hexahedral
  meshing}.
\newblock \bibinfo{journal}{Computer Graphics Forum} \bibinfo{volume}{43},
  \bibinfo{pages}{1--13}.
%Type = Misc
\bibitem[{Eppstein(1996)}]{E96}
\bibinfo{author}{Eppstein, D.}, \bibinfo{year}{1996}.
\newblock \bibinfo{title}{{Linear complexity hexahedral mesh generation}}.
\newblock \bibinfo{note}{Proceedings of the 12th Annual Symposium on
  Computational Geometry, 58--67}.
%Type = Article
\bibitem[{Fang et~al.(2016)Fang, Xu, Bao and Huang}]{fang2016all}
\bibinfo{author}{Fang, X.}, \bibinfo{author}{Xu, W.}, \bibinfo{author}{Bao,
  H.}, \bibinfo{author}{Huang, J.}, \bibinfo{year}{2016}.
\newblock \bibinfo{title}{All-hex meshing using closed-form induced polycube}.
\newblock \bibinfo{journal}{ACM Transactions on Graphics} \bibinfo{volume}{35},
  \bibinfo{pages}{1--9}.
%Type = Article
\bibitem[{Fu et~al.(2016)Fu, Bai and Liu}]{fu2016efficient}
\bibinfo{author}{Fu, X.}, \bibinfo{author}{Bai, C.}, \bibinfo{author}{Liu, Y.},
  \bibinfo{year}{2016}.
\newblock \bibinfo{title}{Efficient volumetric polycube-map construction}.
\newblock \bibinfo{journal}{Computer Graphics Forum} \bibinfo{volume}{35},
  \bibinfo{pages}{97--106}.
%Type = Article
\bibitem[{Gao et~al.(2019)Gao, Shen and Panozzo}]{gao2019}
\bibinfo{author}{Gao, X.}, \bibinfo{author}{Shen, H.},
  \bibinfo{author}{Panozzo, D.}, \bibinfo{year}{2019}.
\newblock \bibinfo{title}{{Feature preserving octree-based hexahedral
  meshing}}.
\newblock \bibinfo{journal}{Computer Graphics Forum} \bibinfo{volume}{38},
  \bibinfo{pages}{135--149}.
%Type = Article
\bibitem[{Guo et~al.(2020)Guo, Liu, Yan and Liu}]{guo_cut-enhanced_2020}
\bibinfo{author}{Guo, H.}, \bibinfo{author}{Liu, X.}, \bibinfo{author}{Yan,
  D.}, \bibinfo{author}{Liu, Y.}, \bibinfo{year}{2020}.
\newblock \bibinfo{title}{Cut-enhanced polycube-maps for feature-aware all-hex
  meshing}.
\newblock \bibinfo{journal}{ACM Transactions on Graphics} \bibinfo{volume}{39},
  \bibinfo{pages}{1--14}.
%Type = Book
\bibitem[{Hatcher(2002)}]{hatcher_algebraic_topology_2002}
\bibinfo{author}{Hatcher, A.}, \bibinfo{year}{2002}.
\newblock \bibinfo{title}{Algebraic Topology}.
\newblock \bibinfo{publisher}{Cambridge University Press}.
%Type = Misc
\bibitem[{He et~al.(2026)He, Deng, Deng, Deng, Liang, Yang, Wang and
  Lei}]{he2026polycubenetduallatentdiffusionmodel}
\bibinfo{author}{He, L.}, \bibinfo{author}{Deng, Q.}, \bibinfo{author}{Deng,
  J.}, \bibinfo{author}{Deng, L.}, \bibinfo{author}{Liang, Y.},
  \bibinfo{author}{Yang, W.}, \bibinfo{author}{Wang, G.}, \bibinfo{author}{Lei,
  N.}, \bibinfo{year}{2026}.
\newblock \bibinfo{title}{{PolycubeNet}: {A} dual-latent diffusion model for
  polycube-based hexahedral mesh generation}.
\newblock \bibinfo{note}{ArXiv:2605.20274, 1--10}.
%Type = Article
\bibitem[{Hu et~al.(2017)Hu, Zhang and Liao}]{HZL2016}
\bibinfo{author}{Hu, K.}, \bibinfo{author}{Zhang, Y.}, \bibinfo{author}{Liao,
  T.}, \bibinfo{year}{2017}.
\newblock \bibinfo{title}{{Surface segmentation for polycube construction based
  on generalized centroidal Voronoi tessellation}}.
\newblock \bibinfo{journal}{Computer Methods in Applied Mechanics and
  Engineering} \bibinfo{volume}{316}, \bibinfo{pages}{280--296}.
%Type = Article
\bibitem[{Hu and Zhang(2016)}]{HZ2015CMAME}
\bibinfo{author}{Hu, K.}, \bibinfo{author}{Zhang, Y.J.}, \bibinfo{year}{2016}.
\newblock \bibinfo{title}{{Centroidal Voronoi tessellation based polycube
  construction for adaptive all-hexahedral mesh generation}}.
\newblock \bibinfo{journal}{Computer Methods in Applied Mechanics and
  Engineering} \bibinfo{volume}{305}, \bibinfo{pages}{405--421}.
%Type = Article
\bibitem[{Huang et~al.(2014)Huang, Jiang, Shi, Tong, Bao and
  Desbrun}]{huang2014}
\bibinfo{author}{Huang, J.}, \bibinfo{author}{Jiang, T.}, \bibinfo{author}{Shi,
  Z.}, \bibinfo{author}{Tong, Y.}, \bibinfo{author}{Bao, H.},
  \bibinfo{author}{Desbrun, M.}, \bibinfo{year}{2014}.
\newblock \bibinfo{title}{$\ell_1$-based construction of polycube maps from
  complex shapes}.
\newblock \bibinfo{journal}{ACM Transactions on Graphics} \bibinfo{volume}{33},
  \bibinfo{pages}{1--11}.
%Type = Article
\bibitem[{Hughes et~al.(2005)Hughes, Cottrell and Bazilevs}]{Hughes05a}
\bibinfo{author}{Hughes, T.J.R.}, \bibinfo{author}{Cottrell, J.A.},
  \bibinfo{author}{Bazilevs, Y.}, \bibinfo{year}{2005}.
\newblock \bibinfo{title}{Isogeometric analysis: {CAD}, finite elements,
  {NURBS}, exact geometry, and mesh refinement}.
\newblock \bibinfo{journal}{Computer Methods in Applied Mechanics and
  Engineering} \bibinfo{volume}{194}, \bibinfo{pages}{4135--4195}.
%Type = Article
\bibitem[{Kuraishi et~al.(2025)Kuraishi, Takizawa and Tezduyar}]{Kuraishi2025}
\bibinfo{author}{Kuraishi, T.}, \bibinfo{author}{Takizawa, K.},
  \bibinfo{author}{Tezduyar, T.E.}, \bibinfo{year}{2025}.
\newblock \bibinfo{title}{A general-purpose {IGA} mesh generation method:
  {NURBS} surface-to-volume guided mesh generation}.
\newblock \bibinfo{journal}{Computational Mechanics} \bibinfo{volume}{75},
  \bibinfo{pages}{159--169}.
%Type = Article
\bibitem[{Li et~al.(2013)Li, Li, Wang and Qin}]{LiBo2012}
\bibinfo{author}{Li, B.}, \bibinfo{author}{Li, X.}, \bibinfo{author}{Wang, K.},
  \bibinfo{author}{Qin, H.}, \bibinfo{year}{2013}.
\newblock \bibinfo{title}{Surface mesh to volumetric spline conversion with
  generalized polycubes}.
\newblock \bibinfo{journal}{IEEE Transactions on Visualization and Computer
  Graphics} \bibinfo{volume}{99}, \bibinfo{pages}{1--14}.
%Type = Article
\bibitem[{Li et~al.(2021)Li, Zhang, Smirnov, Abulnaga and
  Solomon}]{li2021interactive}
\bibinfo{author}{Li, L.}, \bibinfo{author}{Zhang, P.},
  \bibinfo{author}{Smirnov, D.}, \bibinfo{author}{Abulnaga, S.M.},
  \bibinfo{author}{Solomon, J.}, \bibinfo{year}{2021}.
\newblock \bibinfo{title}{Interactive all-hex meshing via cuboid
  decomposition}.
\newblock \bibinfo{journal}{ACM Transactions on Graphics} \bibinfo{volume}{40},
  \bibinfo{pages}{1--17}.
%Type = Article
\bibitem[{Li et~al.(2012)Li, Liu, Xu, Wang and Guo}]{Li2012AMU}
\bibinfo{author}{Li, Y.}, \bibinfo{author}{Liu, Y.}, \bibinfo{author}{Xu, W.},
  \bibinfo{author}{Wang, W.}, \bibinfo{author}{Guo, B.}, \bibinfo{year}{2012}.
\newblock \bibinfo{title}{All-hex meshing using singularity-restricted field}.
\newblock \bibinfo{journal}{ACM Transactions on Graphics} \bibinfo{volume}{31},
  \bibinfo{pages}{1--11}.
%Type = Article
\bibitem[{Lin et~al.(2008)Lin, Jin, Fan and Wang}]{LinJ2008}
\bibinfo{author}{Lin, J.}, \bibinfo{author}{Jin, X.}, \bibinfo{author}{Fan,
  Z.}, \bibinfo{author}{Wang, C.}, \bibinfo{year}{2008}.
\newblock \bibinfo{title}{{Automatic polycube-maps}}.
\newblock \bibinfo{journal}{Advances in Geometric Modeling and Processing}
  \bibinfo{volume}{4975}, \bibinfo{pages}{3--16}.
%Type = Article
\bibitem[{Mandad et~al.(2022)Mandad, Chen, Bommes and
  Campen}]{mandad2022intrinsic}
\bibinfo{author}{Mandad, M.}, \bibinfo{author}{Chen, R.},
  \bibinfo{author}{Bommes, D.}, \bibinfo{author}{Campen, M.},
  \bibinfo{year}{2022}.
\newblock \bibinfo{title}{Intrinsic mixed-integer polycubes for hexahedral
  meshing}.
\newblock \bibinfo{journal}{Computer Aided Geometric Design}
  \bibinfo{volume}{94}, \bibinfo{pages}{102078}.
%Type = Misc
\bibitem[{Mestrallet et~al.(2026)Mestrallet, Bourcier and
  Ledoux}]{mestrallet2026nightmare}
\bibinfo{author}{Mestrallet, S.}, \bibinfo{author}{Bourcier, C.},
  \bibinfo{author}{Ledoux, F.}, \bibinfo{year}{2026}.
\newblock \bibinfo{title}{{Nightmare of polycubes}}.
\newblock
  \bibinfo{note}{\url{https://github.com/LIHPC-Computational-Geometry/nightmare_of_polycubes}}.
%Type = Misc
\bibitem[{Narayanan and
  Persson(2026)}]{narayanan2026hexitlearninghexahedralblock}
\bibinfo{author}{Narayanan, A.}, \bibinfo{author}{Persson, P.O.},
  \bibinfo{year}{2026}.
\newblock \bibinfo{title}{{HexIt}: Learning hexahedral block decomposition with
  expert iteration on combinatorial maps}.
\newblock \bibinfo{note}{ArXiv:2611.10433, 1--21}.
%Type = Article
\bibitem[{Nieser et~al.(2011)Nieser, Reitebuch and
  Polthier}]{nieser2011cubecover}
\bibinfo{author}{Nieser, M.}, \bibinfo{author}{Reitebuch, U.},
  \bibinfo{author}{Polthier, K.}, \bibinfo{year}{2011}.
\newblock \bibinfo{title}{{CubeCover} - parameterization of {3D} volumes}.
\newblock \bibinfo{journal}{Computer Graphics Forum} \bibinfo{volume}{30},
  \bibinfo{pages}{1397--1406}.
%Type = Article
\bibitem[{Owen et~al.(2026)Owen, Brown, Chrisochoides, Garimella, Gu, Ledoux,
  Lei, Quadros, Ray, Winovich and Zhang}]{owen2026survey}
\bibinfo{author}{Owen, S.}, \bibinfo{author}{Brown, N.},
  \bibinfo{author}{Chrisochoides, N.}, \bibinfo{author}{Garimella, R.},
  \bibinfo{author}{Gu, X.}, \bibinfo{author}{Ledoux, F.}, \bibinfo{author}{Lei,
  N.}, \bibinfo{author}{Quadros, R.}, \bibinfo{author}{Ray, N.},
  \bibinfo{author}{Winovich, N.}, \bibinfo{author}{Zhang, Y.J.},
  \bibinfo{year}{2026}.
\newblock \bibinfo{title}{A survey of {AI} methods for geometry preparation and
  mesh generation in engineering simulation}.
\newblock \bibinfo{journal}{Engineering with Computers} \bibinfo{volume}{42},
  \bibinfo{pages}{171}.
%Type = Misc
\bibitem[{Peng et~al.(2026)Peng, Zheng, Wang, Wang, Xiao, Liu, Lei and
  Chen}]{peng2026topologyawarereinforcementlearningcad}
\bibinfo{author}{Peng, J.}, \bibinfo{author}{Zheng, Z.}, \bibinfo{author}{Wang,
  R.}, \bibinfo{author}{Wang, Q.}, \bibinfo{author}{Xiao, J.},
  \bibinfo{author}{Liu, J.}, \bibinfo{author}{Lei, N.}, \bibinfo{author}{Chen,
  X.}, \bibinfo{year}{2026}.
\newblock \bibinfo{title}{Topology-aware reinforcement learning for {CAD}
  decomposition toward all-hexahedral meshing}.
\newblock \bibinfo{note}{ArXiv:2611.12930, 1--16}.
%Type = Article
\bibitem[{Pietroni et~al.(2023)Pietroni, Campen, Sheffer, Cherchi, Bommes, Gao,
  Scateni, Ledoux, Remacle and Livesu}]{pietroni_hex-mesh_2023}
\bibinfo{author}{Pietroni, N.}, \bibinfo{author}{Campen, M.},
  \bibinfo{author}{Sheffer, A.}, \bibinfo{author}{Cherchi, G.},
  \bibinfo{author}{Bommes, D.}, \bibinfo{author}{Gao, X.},
  \bibinfo{author}{Scateni, R.}, \bibinfo{author}{Ledoux, F.},
  \bibinfo{author}{Remacle, J.}, \bibinfo{author}{Livesu, M.},
  \bibinfo{year}{2023}.
\newblock \bibinfo{title}{Hex-mesh generation and processing: A survey}.
\newblock \bibinfo{journal}{ACM Transactions on Graphics} \bibinfo{volume}{42},
  \bibinfo{pages}{1--44}.
%Type = Article
\bibitem[{Qian et~al.(2010)Qian, Zhang, Wang, Lewis, Qidwai and
  Geltmacher}]{qian2010quality}
\bibinfo{author}{Qian, J.}, \bibinfo{author}{Zhang, Y.}, \bibinfo{author}{Wang,
  W.}, \bibinfo{author}{Lewis, A.C.}, \bibinfo{author}{Qidwai, M.A.S.},
  \bibinfo{author}{Geltmacher, A.B.}, \bibinfo{year}{2010}.
\newblock \bibinfo{title}{{Quality improvement of non-manifold hexahedral
  meshes for critical feature determination of microstructure materials}}.
\newblock \bibinfo{journal}{International Journal for Numerical Methods in
  Engineering} \bibinfo{volume}{82}, \bibinfo{pages}{1406--1423}.
%Type = Article
\bibitem[{Qian and Zhang(2012)}]{qian2012automatic}
\bibinfo{author}{Qian, J.}, \bibinfo{author}{Zhang, Y.J.},
  \bibinfo{year}{2012}.
\newblock \bibinfo{title}{{Automatic unstructured all-hexahedral mesh
  generation from B-Reps for non-manifold CAD assemblies}}.
\newblock \bibinfo{journal}{Engineering with Computers} \bibinfo{volume}{28},
  \bibinfo{pages}{345--359}.
%Type = Article
\bibitem[{Schick et~al.(2023)Schick, Dwivedi-Yu, Dess{\`\i}, Raileanu, Lomeli,
  Hambro, Zettlemoyer, Cancedda and Scialom}]{schick_toolformer_2023}
\bibinfo{author}{Schick, T.}, \bibinfo{author}{Dwivedi-Yu, J.},
  \bibinfo{author}{Dess{\`\i}, R.}, \bibinfo{author}{Raileanu, R.},
  \bibinfo{author}{Lomeli, M.}, \bibinfo{author}{Hambro, E.},
  \bibinfo{author}{Zettlemoyer, L.}, \bibinfo{author}{Cancedda, N.},
  \bibinfo{author}{Scialom, T.}, \bibinfo{year}{2023}.
\newblock \bibinfo{title}{Toolformer: Language models can teach themselves to
  use tools}.
\newblock \bibinfo{journal}{Advances in Neural Information Processing Systems}
  \bibinfo{volume}{36}, \bibinfo{pages}{68539--68551}.
%Type = Article
\bibitem[{Schneiders(1996)}]{schneiders1996grid}
\bibinfo{author}{Schneiders, R.}, \bibinfo{year}{1996}.
\newblock \bibinfo{title}{A grid-based algorithm for the generation of
  hexahedral element meshes}.
\newblock \bibinfo{journal}{Engineering with Computers} \bibinfo{volume}{12},
  \bibinfo{pages}{168--177}.
%Type = Misc
\bibitem[{Shinn et~al.(2023)Shinn, Cassano, Berman, Gopinath, Narasimhan and
  Yao}]{shinn_reflexion_2023}
\bibinfo{author}{Shinn, N.}, \bibinfo{author}{Cassano, F.},
  \bibinfo{author}{Berman, E.}, \bibinfo{author}{Gopinath, A.},
  \bibinfo{author}{Narasimhan, K.}, \bibinfo{author}{Yao, S.},
  \bibinfo{year}{2023}.
\newblock \bibinfo{title}{Reflexion: Language agents with verbal reinforcement
  learning}.
\newblock \bibinfo{note}{ArXiv:2303.11366, 1--19}.
%Type = Misc
\bibitem[{Sun et~al.(2025)Sun, Han, Deng, Wang, Qin and
  Gould}]{sun_3d-gpt_2025}
\bibinfo{author}{Sun, C.}, \bibinfo{author}{Han, J.}, \bibinfo{author}{Deng,
  W.}, \bibinfo{author}{Wang, X.}, \bibinfo{author}{Qin, Z.},
  \bibinfo{author}{Gould, S.}, \bibinfo{year}{2025}.
\newblock \bibinfo{title}{{3D-GPT: Procedural 3D modeling with large language
  models}}.
\newblock \bibinfo{note}{2025 International Conference on 3D Vision,
  1253--1263}.
%Type = Article
\bibitem[{Tarini et~al.(2004)Tarini, Hormann, Cignoni and Montani}]{Tarini2004}
\bibinfo{author}{Tarini, M.}, \bibinfo{author}{Hormann, K.},
  \bibinfo{author}{Cignoni, P.}, \bibinfo{author}{Montani, C.},
  \bibinfo{year}{2004}.
\newblock \bibinfo{title}{{Polycube-maps}}.
\newblock \bibinfo{journal}{ACM Transactions on Graphics} \bibinfo{volume}{23},
  \bibinfo{pages}{853--860}.
%Type = Article
\bibitem[{Terahara et~al.(2026)Terahara, Takizawa, Tezduyar and
  Avsar}]{Terahara2026}
\bibinfo{author}{Terahara, T.}, \bibinfo{author}{Takizawa, K.},
  \bibinfo{author}{Tezduyar, T.E.}, \bibinfo{author}{Avsar, R.},
  \bibinfo{year}{2026}.
\newblock \bibinfo{title}{{T}-splines mesh generation for complex geometries:
  Spacecraft parachute aerodynamics}.
\newblock \bibinfo{journal}{Computational Mechanics} \bibinfo{volume}{77},
  \bibinfo{pages}{585--599}.
%Type = Article
\bibitem[{Tong et~al.(2024)Tong, Halilaj and Zhang}]{tong2024hybridoctree}
\bibinfo{author}{Tong, H.}, \bibinfo{author}{Halilaj, E.},
  \bibinfo{author}{Zhang, Y.J.}, \bibinfo{year}{2024}.
\newblock \bibinfo{title}{{HybridOctree\_Hex}: {H}ybrid octree-based adaptive
  all-hexahedral mesh generation with jacobian control}.
\newblock \bibinfo{journal}{Journal of Computational Science}
  \bibinfo{volume}{78}, \bibinfo{pages}{102278}.
%Type = Misc
\bibitem[{Tong and Zhang(2025)}]{tong2025fast}
\bibinfo{author}{Tong, H.}, \bibinfo{author}{Zhang, Y.J.},
  \bibinfo{year}{2025}.
\newblock \bibinfo{title}{{Fast and robust hexahedral mesh optimization via
  augmented Lagrangian, L-BFGS, and line search}}.
\newblock \bibinfo{note}{Proceedings of the 2025 SIAM International Meshing
  Roundtable, 24--33}.
%Type = Article
\bibitem[{Tong and Zhang(2026a)}]{tong2026element}
\bibinfo{author}{Tong, H.}, \bibinfo{author}{Zhang, Y.J.},
  \bibinfo{year}{2026}a.
\newblock \bibinfo{title}{Element-saving hexahedral 3-refinement templates}.
\newblock \bibinfo{journal}{Computer Aided Geometric Design}
  \bibinfo{volume}{127}, \bibinfo{pages}{102550}.
%Type = Article
\bibitem[{Tong and Zhang(2026b)}]{tong2026hexopt}
\bibinfo{author}{Tong, H.}, \bibinfo{author}{Zhang, Y.J.},
  \bibinfo{year}{2026}b.
\newblock \bibinfo{title}{Hex{O}pt: {E}fficient and robust hexahedral mesh
  optimization using rectified hybrid quadratic {J}acobian and geometry-aware
  mapping}.
\newblock \bibinfo{journal}{Computer-Aided Design} \bibinfo{volume}{196},
  \bibinfo{pages}{104073}.
%Type = Article
\bibitem[{Tong and Zhang(2026c)}]{tong2025mchex}
\bibinfo{author}{Tong, H.}, \bibinfo{author}{Zhang, Y.J.},
  \bibinfo{year}{2026}c.
\newblock \bibinfo{title}{{MCHex: {M}arching cubes based adaptive hexahedral
  mesh generation with guaranteed positive Jacobian}}.
\newblock \bibinfo{journal}{ACM Transactions on Graphics,}
  \bibinfo{note}{DOI:10.1145/3858338}.
%Type = Misc
\bibitem[{Tong and Zhang(2026d)}]{tong2026planar}
\bibinfo{author}{Tong, H.}, \bibinfo{author}{Zhang, Y.J.},
  \bibinfo{year}{2026}d.
\newblock \bibinfo{title}{Planar-faced and high-{J}acobian two-refinement
  hexahedral templates}.
\newblock \bibinfo{note}{ArXiv:2609.14729, 1--16}.
%Type = Misc
\bibitem[{Wang et~al.(2007)Wang, He, Li, Gu and Qin}]{Wang07polycubesplines}
\bibinfo{author}{Wang, H.}, \bibinfo{author}{He, Y.}, \bibinfo{author}{Li, X.},
  \bibinfo{author}{Gu, X.}, \bibinfo{author}{Qin, H.}, \bibinfo{year}{2007}.
\newblock \bibinfo{title}{{Polycube splines}}.
\newblock \bibinfo{note}{Symposium on Solid and Physical Modeling, 241--251}.
%Type = Article
\bibitem[{Wang et~al.(2013)Wang, Zhang, Liu and Hughes}]{wang2013trivariate}
\bibinfo{author}{Wang, W.}, \bibinfo{author}{Zhang, Y.}, \bibinfo{author}{Liu,
  L.}, \bibinfo{author}{Hughes, T.J.}, \bibinfo{year}{2013}.
\newblock \bibinfo{title}{Trivariate solid {T}-spline construction from
  boundary triangulations with arbitrary genus topology}.
\newblock \bibinfo{journal}{Computer-Aided Design} \bibinfo{volume}{45},
  \bibinfo{pages}{351--360}.
%Type = Article
\bibitem[{Wei et~al.(2017)Wei, Zhang and Hughes}]{wei17a}
\bibinfo{author}{Wei, X.}, \bibinfo{author}{Zhang, Y.},
  \bibinfo{author}{Hughes, T.J.R.}, \bibinfo{year}{2017}.
\newblock \bibinfo{title}{{Truncated hierarchical tricubic C$^0$ spline
  construction on unstructured hexahedral meshes for isogeometric analysis
  applications}}.
\newblock \bibinfo{journal}{Computers and Mathematics with Applications}
  \bibinfo{volume}{74}, \bibinfo{pages}{2203--2220}.
%Type = Misc
\bibitem[{Yao et~al.(2022)Yao, Zhao, Yu, Du, Shafran, Narasimhan and
  Cao}]{yao_react_2023}
\bibinfo{author}{Yao, S.}, \bibinfo{author}{Zhao, J.}, \bibinfo{author}{Yu,
  D.}, \bibinfo{author}{Du, N.}, \bibinfo{author}{Shafran, I.},
  \bibinfo{author}{Narasimhan, K.}, \bibinfo{author}{Cao, Y.},
  \bibinfo{year}{2022}.
\newblock \bibinfo{title}{{ReAct}: Synergizing reasoning and acting in language
  models}.
\newblock \bibinfo{note}{ArXiv:2210.03629, 1--33}.
%Type = Article
\bibitem[{Yu et~al.(2026a)Yu, Fang, Tong, Liu and
  Zhang}]{yu_ddpm-polycube_2026}
\bibinfo{author}{Yu, Y.}, \bibinfo{author}{Fang, Y.}, \bibinfo{author}{Tong,
  H.}, \bibinfo{author}{Liu, J.}, \bibinfo{author}{Zhang, Y.J.},
  \bibinfo{year}{2026}a.
\newblock \bibinfo{title}{{DDPM}-{Polycube}: {A} denoising diffusion
  probabilistic model for polycube-based hexahedral mesh generation and
  volumetric spline construction}.
\newblock \bibinfo{journal}{Engineering with Computers} \bibinfo{volume}{42},
  \bibinfo{pages}{1}.
%Type = Article
\bibitem[{Yu et~al.(2025)Yu, Fang, Tong and Zhang}]{yu_dl-polycube_2025}
\bibinfo{author}{Yu, Y.}, \bibinfo{author}{Fang, Y.}, \bibinfo{author}{Tong,
  H.}, \bibinfo{author}{Zhang, Y.J.}, \bibinfo{year}{2025}.
\newblock \bibinfo{title}{{DL}-{Polycube}: {D}eep learning enhanced generalized
  polycube method for high-quality hexahedral mesh generation and volumetric
  spline construction}.
\newblock \bibinfo{journal}{Engineering with Computers} \bibinfo{volume}{41},
  \bibinfo{pages}{2069--2092}.
%Type = Article
\bibitem[{Yu et~al.(2026b)Yu, Liu, Tong, Lou and
  Zhang}]{yu_eddpm-polycube_2026}
\bibinfo{author}{Yu, Y.}, \bibinfo{author}{Liu, J.}, \bibinfo{author}{Tong,
  H.}, \bibinfo{author}{Lou, H.}, \bibinfo{author}{Zhang, Y.J.},
  \bibinfo{year}{2026}b.
\newblock \bibinfo{title}{{eDDPM}-polycube: {An} extended diffusion-based
  method for hexahedral mesh and volumetric spline construction}.
\newblock \bibinfo{journal}{Computer Aided Geometric Design}
  \bibinfo{volume}{129}, \bibinfo{pages}{102605}.
%Type = Misc
\bibitem[{Yu et~al.(2022)Yu, Wei, Li, Liu, He and Zhang}]{yu2020hexgen}
\bibinfo{author}{Yu, Y.}, \bibinfo{author}{Wei, X.}, \bibinfo{author}{Li, A.},
  \bibinfo{author}{Liu, J.}, \bibinfo{author}{He, J.}, \bibinfo{author}{Zhang,
  Y.J.}, \bibinfo{year}{2022}.
\newblock \bibinfo{title}{{HexGen and Hex2Spline: Polycube-based} hexahedral
  mesh generation and spline modeling for isogeometric analysis applications in
  {LS-DYNA}}.
\newblock \bibinfo{note}{Springer INdAM Series: Proceedings of INdAM Workshop
  ``Geometric Challenges in Isogeometric Analysis'', 333--363}.
%Type = Article
\bibitem[{Yu et~al.(2020)Yu, Zhang, Takizawa, Tezduyar and
  Sasaki}]{yu2019anatomically}
\bibinfo{author}{Yu, Y.}, \bibinfo{author}{Zhang, Y.J.},
  \bibinfo{author}{Takizawa, K.}, \bibinfo{author}{Tezduyar, T.E.},
  \bibinfo{author}{Sasaki, T.}, \bibinfo{year}{2020}.
\newblock \bibinfo{title}{Anatomically realistic lumen motion representation in
  patient-specific space--time isogeometric flow analysis of coronary arteries
  with time-dependent medical-image data}.
\newblock \bibinfo{journal}{Computational Mechanics} \bibinfo{volume}{65},
  \bibinfo{pages}{395--404}.
%Type = Misc
\bibitem[{Zhang(2013)}]{zhang2013challenges}
\bibinfo{author}{Zhang, Y.J.}, \bibinfo{year}{2013}.
\newblock \bibinfo{title}{Challenges and advances in image-based geometric
  modeling and mesh generation}.
\newblock \bibinfo{note}{Image-Based Geometric Modeling and Mesh Generation,
  1--10}.
%Type = Book
\bibitem[{Zhang(2016)}]{ref:zhangbook}
\bibinfo{author}{Zhang, Y.J.}, \bibinfo{year}{2016}.
\newblock \bibinfo{title}{Geometric Modeling and Mesh Generation from Scanned
  Images}.
\newblock \bibinfo{publisher}{Chapman and Hall/CRC}.
%Type = Article
\bibitem[{Zhang and Bajaj(2006)}]{ZhangJ2006}
\bibinfo{author}{Zhang, Y.J.}, \bibinfo{author}{Bajaj, C.L.},
  \bibinfo{year}{2006}.
\newblock \bibinfo{title}{Adaptive and quality quadrilateral/hexahedral meshing
  from volumetric data}.
\newblock \bibinfo{journal}{Computer Methods in Applied Mechanics and
  Engineering} \bibinfo{volume}{195}, \bibinfo{pages}{942--960}.
%Type = Article
\bibitem[{Zhang et~al.(2007)Zhang, Bazilevs, Goswami, Bajaj and
  Hughes}]{Zhang20072943}
\bibinfo{author}{Zhang, Y.J.}, \bibinfo{author}{Bazilevs, Y.},
  \bibinfo{author}{Goswami, S.}, \bibinfo{author}{Bajaj, C.L.},
  \bibinfo{author}{Hughes, T.J.R.}, \bibinfo{year}{2007}.
\newblock \bibinfo{title}{{Patient-specific vascular NURBS modeling for
  isogeometric analysis of blood flow}}.
\newblock \bibinfo{journal}{Computer Methods in Applied Mechanics and
  Engineering} \bibinfo{volume}{196}, \bibinfo{pages}{2943--2959}.

\end{thebibliography}

\section*{AI Declaration}
During the preparation of this work, the authors used \emph{ChatGPT-6}
to improve the language. After using this tool, the authors reviewed and edited
the content as needed and take full responsibility for the content of the
publication.

\end{document}